\documentclass[final]{cas-dc}
\usepackage{amsmath,amssymb,amsfonts}
\usepackage{algorithmic}
\usepackage{algorithm}
\usepackage{array}
\usepackage[caption=false,font=normalsize,labelfont=sf,textfont=sf]{subfig}
\usepackage{textcomp}
\usepackage{stfloats}
\usepackage{hyperref}
\usepackage[normalem]{ulem}
\hypersetup{
    colorlinks=true,
    linkcolor=black, 
    citecolor=black, 
    filecolor=black, 
    urlcolor=black}
\usepackage{verbatim}
\usepackage{graphicx}
\usepackage{cite}
\usepackage{gensymb}

\usepackage{soul}
\usepackage{color}
\definecolor{cgreen}{rgb}{0.0, 0.42, 0.24}
\definecolor{darkBlue}{rgb}{0,0,0.6}

\def\YZ#1{\textcolor{blue}{#1}}

\def\DM#1{\textcolor{blue}{#1}}
\def\DMsupp#1{}%{\textcolor{blue}{\sout{#1}}}
\def\DMcomment#1{}%{\textcolor{blue}{[DM:#1}]}

\def\JI#1{\textcolor{blue}{#1}}
\def\suppJI#1{}%{\textcolor{green}{\sout{#1}}}
\def\remJI#1{}%{\footnote{\color{green}{[JI: #1]}}}

\def\CH#1{\textcolor{blue}{#1}}
\def\suppCH#1{}%{\textcolor{orange}{\sout{#1}}}
\def\remCH#1{}%{\footnote{\color{orange}{[CH: #1]}}}

\let\YZ\relax
\let\DM\relax
\let\JI\relax
\let\CH\relax

\newcommand{\dmfoot}[1]{}%\protect\footnote{\textcolor{cgreen}{#1}}}

\newcommand{\question}[1]{}%\textcolor{orange}{(#1) ?}}
\newcommand{\add}[1]{\textcolor{black}{#1}}

\input alphabet

\def\R{\mathbb{R}}
\def\T{^\mathsf {T}}
\def\var{\operatorname{var}}
\def\varemp{\widetilde{\var}}

\newcommand{\figc}[2][]
   {\setlength{\tabcolsep}{0pt}\begin{tabular}{c}\includegraphics[#1]{#2}\end{tabular}}
   
\usepackage{tabularx} % Include this in your preamble
\usepackage{tikz}
\usepackage{booktabs}
\usepackage{bbding}
\usepackage{multirow}
\usepackage{pifont}
\begin{document}

\let\WriteBookmarks\relax

\shorttitle{Variance of Diffusion Restoration Models}
\shortauthors{Y. Zhang et~al.}

\title[mode=title]{Image Quality Improvement based on the Variance of Diffusion Restoration Models: an Application to SAR and Medical Ultrasound \CH{Imagery}}
%Diffusion Model Variance: Application to SAR and Medical Ultrasound
%Image Despeckling in SAR and Medical Ultrasound based on the Variance of Diffusion Models
%Image Despeckling in SAR and Medical Ultrasound based on the Variance of Diffusion Models
%Speckle Reduction in SAR and Ultrasound Imaging with the Stochasticity of Diffusion Models}

%\tnotemark[1,2]
\tnotetext[1]{This work has been supported by the European Regional Development Fund (FEDER), the Pays de la Loire region on the Connect Talent scheme (MILCOM Project) and Nantes Métropole (Convention 2017-10470).}

%\tnotetext[2]{...}

\author[1]{Yuxin Zhang}
\author[1]{Clément Huneau}
\cormark[1]
\author[1]{Jérôme Idier}
\author[1]{Diana Mateus}

\affiliation[1]{Nantes Universite, Ecole Centrale Nantes, CNRS, LS2N, UMR 6004, F-44000 Nantes, France.}

\cortext[cor1]{Corresponding author: clement.huneau@ls2n.fr}

%\begin{graphicalabstract}
%\includegraphics{figs/cas-grabs.pdf}
%\end{graphicalabstract}

%\begin{highlights}
%\item Research highlights item 1
%\item Research highlights item 2
%\item Research highlights item 3
%\end{highlights}


\begin{abstract}
The combination of speckle, additive noise and blurring poses a major challenge in coherent imaging modalities such as Synthetic Aperture Radar (SAR), degrading image quality and hindering accurate interpretation.
This paper proposes a hybrid restoration framework that integrates a physical model with a pretrained diffusion-based generative prior. Beyond addressing additive noise and system degradations, we introduce a novel empirical model—logistic-plus-linear in form—to characterize the stochasticity of diffusion sampling in the presence of multiplicative speckle noise. Leveraging this characterization, we use the empirical variance from multiple diffusion samples to estimate noise-free images. The proposed method operates directly on uncompressed beamformed data, preserving statistical properties often lost in conventional despeckling techniques. We evaluate the approach on both numerical data and real-world SAR and US datasets. Results demonstrate its effectiveness and competitiveness compared to state-of-the-art methods, both quantitatively and qualitatively, showcasing its potential as a general-purpose reconstruction and despeckling solution across coherent imaging systems. \YZ{The code is available at  \href{https://github.com/Yuxin-Zhang-Jasmine/DiffusionDespeckle_US_SAR}{https://github.com/Yuxin-Zhang-Jasmine/DiffusionDespeckle\_US\_SAR}}\remCH{do we let this in the abstract ?}.
\end{abstract}

\maketitle 

\section{Introduction}
\label{sec:Introduction}
%SOA

% Imaging systems affected by speckle
Coherent imaging systems, such as Synthetic Aperture Radar (SAR), Ultrasound (US), Synthetic Aperture Sonar (SAS), and Optical Coherence Tomography (OCT), \CH{use}\suppCH{leverage}\remCH{(R2) would not have used the verb to leverage because it is often overused by Large Language Models} wave coherence to inspect surface and subsurface structures. In these systems, waves penetrate a medium and reflect upon encountering an object or boundary with differing dielectric (SAR), acoustic (US and SAS), or optical (OCT) properties. The resulting echoes form the basis for image reconstruction, typically through advanced signal processing to convert raw measurements into interpretable representations.

% Problems caused by speckle  
A common limitation in \CH{every }coherent imaging system\remCH{Reformulate to make it clear that speckle hampers every automatic and human use of such images (R2)} is speckle, a granular pattern inherent to the imaging physics that arises from interference among waves scattered from sub-resolution reflectors within each resolution cell. For example, in SAR, transmitted electromagnetic waves interact with the Earth's surface, where sub-wavelength roughness creates multiple scatterers per resolution cell, whose coherent interference generates speckle in reconstructed images. Similarly, in medical US, acoustic waves penetrate biological tissues containing numerous small scatterers, such as cellular structures and organelles, causing backscattering and interference. While speckle can provide useful information about surface roughness or tissue microstructure, it is often regarded as noise that degrades image quality and hinders accurate interpretation.

% The goal of this paper
This work focuses on \JI{improving image quality in the presence of speckle.} Although different coherent imaging systems rely on different wave types and serve distinct applications, their shared principles, including synthetic aperture transmissions, reflection-based acquisitions, and signal-processing reconstruction methods, suggest potential cross-modality solutions. 
In this study, we focus on SAR and US as representative cases, motivated by their widespread applications: SAR provides all-weather Earth observations, with speckle affecting geological monitoring and military applications, while US is widely used in medical diagnostics, where speckle affects tumors detection and organs assessment. 
%\sout{While SAS and OCT have specialized applications, their scopes remain more limited in comparison.}

% 1st branch of techniques for despeckling

%The most straightforward 
\add{Conventional} despeckling methods, such as multi-look processing in SAR \cite{SARtutorial2013} and spatial compounding in ultrasound (US) \cite{UStutorial2020}, reduce speckle variance by averaging multiple identically distributed but partially decorrelated measurements of the same scene. In SAR, multiple looks are generated by partitioning the \add{synthetic aperture or signal bandwidth into partially decorrelated subapertures or subbands, whose detected intensities are then incoherently averaged}. In ultrasound, spatial compounding averages images acquired from different insonification angles or probe positions. However, these approaches generally come at the cost of reduced spatial resolution and/or frame rate. The more general Non-Local Means (NLM) approach~\cite{NLM_natural2005_code, NLM_SAR2014, NLM_SAR2019_code, NLM_US2009_OBNLM_code, NLM_US2016} follows a similar principle 
%but averages similar patches at arbitrary locations
of statistical correlation between similar noisy
patches at arbitrary locations but within the same image.  
% 2nd branch of techniques for despeckling

\add{Other general despeckling methods include the bilateral~\cite{BF_natural1998_code, BF_SAR2011, BF_US2010} 
and wavelet-based filtering~\cite{wavelet_SAR2001, wavelet_SAR2002, wavelet_US2006, wavelet_US2010}. 
However, the above methods tend to oversmooth fine textures, present artifacts or residual speckle, and are sensitive to parameter tuning~\cite{GAN_SAR2024}.}

\question{SAR despeckling methods using DDPMs compare against: : Lee filter, Kuan Filter, Gamma MAP filter, PPB filter and, SRAD}

% DL-based despeckling
Advances in deep learning have shown remarkable potential in reducing speckle noise~\cite{CNN_SCUNet_natural_code}. Several Convolutional Neural Networks (CNNs) architectures have been developed for both SAR~\cite{CNN_SAR2020_1, CNN_SAR2020_2, CNN_SAR2020_3,  CNN_SAR2021_1_code_semi, CNN_SAR2021_2_code_self, CNN_SAR2020_4_code_self} and US imaging~\cite{CNN_US2018, CNNGAN_US2022_code, CNN_US2023, CNN_US2022_code_self,
CNN_US2024_self}, with training strategies ranging from fully-~\cite{CNN_SAR2020_1, CNN_SAR2020_2, CNN_SAR2020_3, CNN_US2018, CNNGAN_US2022_code, CNN_US2023} to semi-~\cite{CNN_SAR2021_1_code_semi} and self-supervised learning~\cite{CNN_SAR2021_2_code_self, CNN_SAR2020_4_code_self, CNN_US2022_code_self, CNN_US2024_self}. 
\question {DDPM SAR despeckling papers compare against SAR-CNN, ID-GAN, MoNet, MRDDANet, SAR CAM, do any of the above match?}
\add{Recently, generative models have also been proposed for despeckling. }
% DM
%For instance, Saha \textit{et al.}~\cite{GAN_SAR2024} extract speckle noise from SAR data with a Generative Adversarial Network (GAN), and predict the noise level and restore a clean image with a CNN. 
%Liu \textit{et al.}~\cite{GAN_US2023} remove US speckle using a CycleGAN to transfer styles between noisy and noise-free data domains.
\add{Several variants of Generative Adversarial Networks (GAN) have been developed, for instance, performing style transfer between noisy and noise-free domains with a cycle consistency loss~\cite{GAN_US2023}, or combining several CNN modules that separately estimate the noise level prior to restoring the image~\cite{GAN_SAR2024}.
However, GANs are known to suffer from mode collapse and convergence issues~\cite{DDPM}. Diffusion models have emerged as an alternative to overcome GAN's shortcomings in the domain of natural image generation
~\cite{DDPM, iDDPM, guidedDiffusion, DDIM}. They have also shown some effectiveness in despeckling both SAR~\cite{Diff_both_sddpm, Diff_SAR_ddpm, Diff_SAR_swin} and US~\cite{Diff_both_sddpm} images. 
Perera \textit{et al.} \cite{Diff_SAR_ddpm} adapted the Denoising Diffusion Probabilistic Model (DDPM)~\cite{iDDPM} to SAR despeckling by training the model on simulated speckled data and conditioning each inference iteration on the concatenation of the original noisy image and its current denoised version. %, and averaging the inference results over several shifted and wrapped versions of the image as post-processing. ++
Guha \textit{et al.} \cite{Diff_both_sddpm} modify the forward model to consider multiplicative instead of additive noise through a log transformation of the data, while Pan \textit{et al.}~\cite{Diff_SAR_swin} focus on architectural modifications by including transformer blocks into the initial model. To avoid the need for paired noisy-clean data, the above methods are trained in a self-supervised fashion using a simple multiplicative noise model to generate synthetic data. However, in both SAR and US data, additional degradation factors %include multiplicative and additive
\DM{beyond multiplicative noise include additive}
noise, as well as blurring due to the acquisition system's point-spread function. Moreover, training or fine-tuning a model for each combination of noise and degradation is inefficient. Therefore, instead of modifying the training process or the forward/reverse diffusion formulations, we propose adopting an inverse-problem formulation that enables conditioning a plain DDPM model to the observations, but considering any arbitrary degradation matrix at test time.}

%Perera aggregates over the aggregates
%Pan aggregates over downsampled versions
%\cite{Diff_US_meius,Diff_US_eusipco}

% Diffusion stochasticity and EUSIPCO
Instead of conventionally training a “task-specific” neural network, diffusion-based inverse problem solvers~\cite{diffIPS_ddrm, diffIPS_songY} use pre-trained neural networks to encode only data priors that control the type of images that can be generated, and condition the generation on the observations. The stochastic nature of a diffusion model leads to varying posterior samples under different noise initializations. \add{This variability has been exploited in DDPM despeckling by averaging the inference results over several transformed versions of the input image \cite{Diff_SAR_ddpm,Diff_SAR_swin} as a post-processing step. Furthermore,} studies have demonstrated that the variance of the samples is non-uniform and tends to delineate edges or uncertain regions of the reconstructed objects~\cite{Stochastic_snips, Stochastic_conffusion, Stochastic_scoreMRI}. Unlike such \add{averaging} or uncertainty interpretations, %our recent work proposed 
\add{we propose} a novel perspective on the diffusion variance as an estimator for US images~\cite{Diff_US_eusipco}, consistent with the multiplicative noise present in US reflectivity maps.

\question {Guha US+SAR but arxiv 2023 and still unpublished}
\question{Pan et al  MDPI Sensors publication, has some issues, notably the loss function is modified, losing the nice framework }

% Mathematical representation of speckle 
Our method~\cite{Diff_US_eusipco} employs a \add{more complete} mathematical model of speckle noise. Unlike most existing methods~\cite{NLM_SAR2014, NLM_SAR2019_code, NLM_US2009_OBNLM_code, NLM_US2016, AD_both2002_SRAD_code, AD_SAR2015, AD_US2007_OSRAD, AD_US2014_ADMSS_code, BF_natural1998_code, BF_SAR2011, BF_US2010, wavelet_SAR2001, wavelet_SAR2002, wavelet_US2006, wavelet_US2010, CNN_SAR2020_1, CNN_SAR2020_2, CNN_SAR2020_3,  CNN_SAR2021_1_code_semi, CNN_SAR2021_2_code_self, CNN_SAR2020_4_code_self, CNN_US2018, CNNGAN_US2022_code, CNN_US2023, CNN_US2022_code_self,
CNN_US2024_self, GAN_SAR2024, GAN_US2023, Diff_both_sddpm, Diff_SAR_ddpm, Diff_SAR_swin}, which typically use input data that has already undergone magnitude calculation, envelope detection, and sometimes log compression, 
\add{our approach uses as observations the beamformed image before such transformations. Moreover, we model speckle as standard-normal multiplicative noise;
\CH{based on the model of fully developed speckled, commonly assumed in despeckling methods.}\suppCH{the indeed, since the scattering events are independent random variables, their sum follows a normal distribution according to the central limit theorem.}
Finally, we consider additional degradations; in particular, 
%models speckle as standard normal multiplicative noise, with the beamformed image treated as the direct measurement. 
%Additionally, 
we account for convolution effects induced by the imaging system's point spread function, and for additive noise from sources such as electromagnetic interference and model inaccuracies. While these degradation factors are often neglected for simplicity, 
%in the despeckling problem,
we choose to retain them in our approach, as they provide a more accurate reflection of the underlying data.}

% From our previous work to the current one
This paper extends our previous work~\cite{Diff_US_eusipco}, where we proposed to recover clean images from noisy US Radio-Frequency (RF) measurements, using stochastic diffusion models. While effective, the diffusion sampling behavior in \cite{Diff_US_eusipco} was only validated on a limited US dataset, calling for further investigation. In this work, we conduct extensive numerical experiments on a broader dataset \DMsupp{to}\DM{and} refine the formulation of diffusion sampling behavior. We also extend the applicability of the method from US to SAR, demonstrating its versatility across both medical and remote sensing domains. 

% organization of the following sections
The remainder of the paper is organized as follows. In Sect.~\ref{sec:Background}, we provide background on score-based diffusion models. Sect.~\ref{sec:Method} details our methods, including an inverse problem model that accounts for three types of degradation (Subsect.~\ref{sec:Method_1}), a diffusion-based solver for linear inverse problems (Subsect.~\ref{sec:Method_2}), and empirical formulations of diffusion sampling behavior that underpin our approach to multiplicative noise reduction (Subsect.~\ref{sec:Method_3}). Image quality metrics are presented in Sect.~\ref{sec:Metrics}. Experimental results on both synthetic and real data are reported in Sect.~\ref{sec:NumericalExpe} and \ref{sec:ValidationRealData}, respectively. Finally, we discuss the results and conclude in Sect.~\ref{sec:Discussion_Conclusion}.

\section{Background on Diffusion Models}
\label{sec:Background}
This section provides the theoretical background of diffusion models. %, which form the foundation of our  method. 
We begin with the core concepts and the mathematical formulations of the framework, followed by the training objective of the neural network and a fast unconditional sampling technique.

\subsection{Score-based Generative Modeling}
Diffusion models have become a prominent class of generative models due to their precise estimation of complex data distributions. \DMsupp{In contrast to energy-based models with normalization issues, or GANs lacking explicit probability densities}\DM{While energy-based models may face challenges in likelihood normalization due to intractable partition functions, and standard GANs rely on implicit generative distributions without explicitly specifying a tractable probability density function,}\remCH{do they refer to lack of statistical modelling? Elaborate further (R2)} diffusion models leverage the score function (i.e., the gradient of the log-probability density function), to bypass normalization while preserving distribution details.

A diffusion model typically involves two main processes: a forward noise-adding process, which is defined in an explicit way, and a backward denoising process, which relies on a trained neural network. Mathematically, both processes can be described by Stochastic Differential Equations (SDEs) indexed by a continuous time variable $t \in [0, T]$~\cite{SDEs}.

%The forward SDE gradually adds noise to clean data \suppCH{$\xv_0 \sim p_0$}\CH{$\xv_0$ with a probability density function $p_0$} \remCH{(R2) meaning of $\sim$ symbol? this symbol should be use for prob. distribution (law) not for density function}, progressively transforming it into Gaussian noise \suppCH{$\xv_T \sim p_T$}\CH{$\xv_T$ with a probability density function $p_T$}~\cite{SDEs}:
The forward SDE gradually adds noise to clean data $\xv_0$ \suppJI{$\sim p_0$}, progressively transforming it into Gaussian noise $\xv_T$ \suppJI{$\sim p_T$}~\cite{SDEs}:
\begin{equation}
    \mathrm{d}\xv = \mathbf{f}(\xv, t) \, \mathrm{d}t + g(t) \, \mathrm{d}\mathbf{w},
    \label{Equ:SDE-forward}
\end{equation}
where $\fv$ is vector-valued, $\wv$ denotes Brownian motion, and $g$ is a scalar function controlling the noise scale. To reverse this process, the corresponding backward SDE, which flows from $t=T$ to $t=0$, is formulated according to \cite{SDEs, SDEs_reverse} as:
\begin{equation}
    \mathrm{d}\xv = \left[\mathbf{f}(\xv, t) - g(t)^2 \nabla_{\xv} \log p_t(\xv)\right] \mathrm{d}t + g(t) \, \mathrm{d}\overline{\mathbf{w}}, 
    \label{Equ:SDE-reverse}
\end{equation}
where $\overline{\mathbf{w}}$ denotes the reverse Brownian motion, \JI{and $p_t$ is the probability density of $\xv_t$.}
\DM{The term} $\nabla_{\xv} \log p_t(\xv)$ is the score function \suppJI{of $\xv_t$}, typically approximated by a trained neural network.

\subsection{Training Objective}

In practice, the forward noise perturbation is implemented as a discretization of the SDE in~\eqref{Equ:SDE-forward}.
\suppCH{A perturbation kernel, denoted by $q$, is used to transform clean data $\xv_0$ into its noisy counterpart $\xv_t$. This kernel is modeled as a Gaussian distribution:
%\begin{equation}
$    q(\xv_t \mid \xv_0) = \mathcal{N}(\xv_t; a_t \xv_0, b_t^2 \Iv),$
%    \label{Equ:noiseKernel_distri}
%\end{equation}
where $a_t$ and $b_t$ are predefined scaling coefficients. Under this formulation, the noisy data can be expressed as:}\CH{A sample $\xv_t$ is corrupted from $\xv_0$ following:}
\begin{equation}
    \xv_t = a_t \xv_0 + b_t \epsilonb,
    \label{Equ:noiseKernel}
\end{equation}
where \CH{$a_t$ and $b_t$ are predefined scaling coefficients, and} $\boldsymbol{\epsilon} \sim \mathcal{N}(\mathbf{0}, \Iv)$.
\DMsupp{CH{Thus, the distribution $q(\xv_t \mid \xv_0)$ is also Gaussian.}}\DM{Thus, $\xv_t \mid \xv_0 \sim \mathcal{N}(a_t\xv_0, b_t^2\Iv)$, i.e., the perturbation kernel has density $q(\xv_t \mid \xv_0) = \mathcal{N}(\xv_t; a_t\xv_0, b_t^2\Iv)$, and the marginal density of $\xv_t$ is $p_t(\xv_t)=\int q(\xv_t\mid\xv_0)p(\xv_0)d\xv_0$.} 
\remJI{Unless $q$ is useful elsewhere, its introduction could be skipped.\DMcomment{q is used in the KL term next page. Perturbation kernel is the standard name in the literature, we could also write the conditional distribution of the perturbed samples.}}

The backward denoising process is implemented through a discretization of the reverse-time SDE in~\eqref{Equ:SDE-reverse}, with a neural network used to approximate the score function. A common training objective is Denoising Score Matching (DSM), 
\DMsupp{where the score function is estimated by learning the noise residual. This equivalence can be derived as follows:} 
\DM{in which the network regresses the score of the perturbation kernel $q(\xv_t | \xv_0)$, which is tractable, instead of the intractable marginal score $\nabla_{\xv_t}\log p_t(\xv_t)$.
Both share the same minimizer, and the kernel score is directly related to the noise residual}:
\begin{align}
    %\nabla_{\xv_t} \log p_t(\xv_t) &= \nabla_{\xv_t} \log p_t(\xv_t\mid\xv_0) \nonumber\\
%&\overset{\eqref{Equ:noiseKernel_distri}}{=} -\nabla_{\xv_t}\frac{{(\xv_t - a_t\xv_0)}^2}{2b_t^2}
%\overset{\eqref{Equ:noiseKernel}}{=} -\frac{\epsilonb}{b_t}.
\DM{\nabla_{\xv_t} \log q(\xv_t \mid \xv_0) } 
&
\CH{ = -\nabla_{\xv_t}\frac{{\|\xv_t - a_t\xv_0\|}^2}{2b_t^2}
=} -\frac{\epsilonb}{b_t}.
\end{align}

Because training a separate network for each noise level~$t$ is not scalable, diffusion models are designed to be noise-conditional. The network takes both the noisy data and its associated noise level as input, and outputs the predicted noise $\epsilonb_{\thetab}(\xv_t, t)$, where $\thetab$ denotes the network parameters. Thus, the training loss of DSM is defined as:
\begin{equation}
    L_{\mathrm{DSM}} := 
    %\mathbb{E}_{t, \xv_0, \epsilonb}\left[\left\|\epsilonb-\epsilonb_{\thetab}(\xv_t, t)\right\|^2\right],
    %\CH{\frac1T \sum\limits_{t=0}^T\left\|\epsilonb-\epsilonb_{\thetab}(\xv_t, t)\right\|^2.}
    \DM{\mathbb{E}_{\xv_0, \epsilonb}\left[\frac1T \sum\limits_{t=1}^T\left\|\epsilonb-\epsilonb_{\thetab}(\xv_t, t)\right\|^2\right]},
    \remCH{Yuxin, can you check if this new formulation is what you actually did}
    \label{Equ:Lsimple}
\end{equation}
\suppCH{where $\mathbb{E}_{t}$ corresponds to an average over the considered time interval $[0,T]$.}
\DM{where the inner sum averages over the diffusion timesteps, and the expectation
is in practice approximated by an average over a minibatch of samples.}

Despite the efficiency of DSM~\cite{SDEs, DDPM} to further improve model performance—particularly with fewer diffusion steps—Alex \textit{et al.}~\cite{iDDPM} proposed incorporating an additional Variational Lower Bound (VLB) loss, derived by interpreting diffusion models as Variational AutoEncoders (VAEs). This leads to a hybrid training loss:% formulated as:
\begin{equation}
    L_{\mathrm{hybrid}} = L_{\mathrm{DSM}} + \eta L_{\mathrm{VLB}},
    \label{Equ:Lhybrid}
\end{equation} 
with
\begin{equation*}
\begin{aligned}
L_{\mathrm{VLB}} & :=\sum_{t=0}^T L_{t}, \\
L_0 & :=-\log p_{\boldsymbol{\theta}}\left(\xv_0 \mid \xv_1\right), \\
\JI{\text{for all } t=1,\ldots,T-1,~~
L_{t}} & :=
\DM{D_\text{KL}\left(q\left(\xv_{t-1} \mid \xv_t, \xv_0\right) \| p_{\boldsymbol{\theta}}\left(\xv_{t-1} \mid \xv_t\right)\right),} %DM this is how it is written in the original paper
%D_\text{KL}\left(q\left(\xv_{t} \mid \xv_T, \xv_0\right) \| p_{\boldsymbol{\theta}}\left(\xv_{t} \mid \xv_T\right)\right),
\\
L_T & :=D_\text{KL}\left(q\left(\xv_T \mid \xv_0\right) \| p\left(\xv_T\right)\right), 
\end{aligned}
\end{equation*}
where the hyperparameter $\eta$, used to balance the two losses, is empirically set to 0.001~\cite{iDDPM}. Each term in $L_{\mathrm{VLB}}$, except for $L_0$, is a \suppCH{KL divergence}\CH{Kullback-Leibler divergence, noted $D_\text{KL}$,} between two Gaussian distributions. In this work, all diffusion models were developed using the hybrid loss in~\eqref{Equ:Lhybrid} to take advantage of both training objectives.

\subsection{Fast Sampling}
After training, the neural network is employed to generate clean data by solving the reverse-time SDE in~\eqref{Equ:SDE-reverse}. However, this procedure typically requires a large number of iterations (e.g., up to 1000 or even 4000 steps, as reported in~\cite{iDDPM}), resulting in a significant computational burden. To address this inefficiency, recent studies have proposed sampling acceleration techniques based on Ordinary Differential Equations (ODEs), such as Denoising Diffusion Implicit Models (DDIM)~\cite{DDIM}, which reduce the number of sampling steps while maintaining high sample quality.

By defining the coefficients $a_t$ and $b_t$ in~\eqref{Equ:noiseKernel} as $\sqrt{\overline{\alpha}_t}$ and $\sqrt{1-\overline{\alpha}_t}$, respectively, the noisy data can be expressed as:
\begin{equation}
    \xv_t = \sqrt{\overline{\alpha}_t}\xv_0 + \sqrt{1-\overline{\alpha}_t}\epsilonb.
\end{equation}
This formulation is commonly referred to as a variance-preserving noise schedule. Based on this, one DDIM sampling step is given by:
\begin{equation}
    \widehat{\xv}_s = \sqrt{\overline{\alpha}_s} \widehat{\xv}_{0|k} + \sqrt{1-\overline{\alpha}_s-\sigma_k^2}\boldsymbol{\epsilon}_{\boldsymbol{\theta}}(\xv_k, k) + \sigma_k \boldsymbol{\epsilon},
\label{Equ:samplingStochasticity}
\end{equation}
where $0 \leq s < k \leq T$, $\epsilonb \sim \mathcal{N}(\mathbf{0}, \Iv)$ introduces stochasticity, and $\sigma_k$ is a hyperparameter controlling the level of randomness during sampling. Here, $\widehat{\xv}_s$ denotes the predicted noisy sample at step $s$, and $\widehat{\xv}_{0|k}$ represents the predicted clean sample at step $k$, computed as:
\begin{equation}
    \widehat{\xv}_{0|k} =\frac{1}{\sqrt{\overline{\alpha}_k}}\left(\xv_k - \sqrt{1-\overline{\alpha}_k}\boldsymbol{\epsilon}_{\boldsymbol{\theta}}(\xv_k,k) \right).
\end{equation}

\subsection{Stochasticity of Diffusion Models}
Diffusion models are designed to model complex probability distributions. If the sampling process is fully deterministic (e.g., setting $\sigma_k = 0$ in~\eqref{Equ:samplingStochasticity}), it can still produce plausible outputs but at the cost of reduced diversity. In such cases, the same input noise leads to identical outputs, limiting the capacity of the model to represent the full underlying distribution.

In contrast, introducing stochasticity into the sampling process enables the model to explore multiple plausible outputs, thereby enhancing sample diversity and better reflecting the learned distribution. Therefore, some degree of randomness is essential for diffusion models to capture uncertainty and generate diverse outputs from a single model.

In this paper, we investigate the role of stochasticity in diffusion sampling and demonstrate its effectiveness in removing standard normal multiplicative (speckle) noise, instead of only additive noise. Motivated by boundary effects at the limits of training datasets, we refine the stochastic behavior formulation proposed in~\cite{Diff_US_eusipco} by introducing a logistic term. Through comprehensive statistical analysis under varying dynamic ranges of ground truth, additive noise levels, and degradation types, we demonstrate both the effectiveness of the refinement and the generality of the resulting despeckling approach. Finally, experiments on real SAR and US datasets further validate its practical utility.

\section{Methods}
\label{sec:Method}
\subsection{Inverse Problem Model for SAR and US Imaging}
\label{sec:Method_1}

The presence of speckle is due to the coherent interaction of transmitted waves with the medium or target.
The scattered waves combine constructively and destructively, creating a grainy appearance in the reconstructed image that hampers image quality. 
According to the number of scatterers per resolution cell, their spatial distribution, and the imaging system characteristics, the speckle pattern can be categorized into three classes~\cite{Speckle_3patterns}: fully formed speckle (FFS), nonrandomly distributed with long-range order (NRLR), and nonrandomly distributed with short-range order (NRSR).
FFS occurs when numerous randomly distributed scatterers exist within a resolution cell, as seen in rough terrain in SAR and blood cells in US.
It is the most common speckle pattern in various imaging scenarios.
NRLR arises when scatterers exhibit a coherent arrangement over larger distances, resulting in spatially varying backscattered intensity; examples include structured environments such as \DMsupp{agricultural fields or} urban areas with aligned buildings in SAR, and liver lobules in US.
NRSR is characterized by coherent structures within a random scatterer region, such as organ surfaces and blood vessels in US, and the surfaces of bridges or roads in SAR.
While all three patterns are significant, this paper focuses on FFS due to its widespread prevalence and greater universality in both SAR and US applications~\cite{AD_both2002_SRAD_code, wavelet_SAR2002}.

\CH{Let $o$ be the complex amplitude of the echo from a resolution cell. 
This amplitude follows a coherent scatterer model~\cite{goodman_speckle_2020,yue_synthetic_2021}\remCH{adding ref proposed by R2} that we briefly summarize hereafter.
Assuming independent scattering events, it follows from the central limit theorem that the distribution of $o$ converges, for a large number of scattering events, towards a circular complex Gaussian law: 
\begin{equation}
    f(o)=\frac1{\pi p^2}\eD^{-|o|^2/p^2},
\end{equation}
where $p$ is a real positive value called amplitude reflectivity in SAR, or echogenicity in US. The inverse problem is to estimate $p$ from the echo amplitude $o$. Considering the real and imaginary components of $o$ separately, this distribution also reads
\begin{equation}
    f(o)=
    \frac1{\sqrt{2\pi p^2/2}} \eD^{-\mathfrak{Re}(o)^2/p^2}
    \frac1{\sqrt{2\pi p^2/2}} \eD^{-\mathfrak{Im}(o)^2/p^2},
    \label{Equ:jointgaussian}
\end{equation}
where each component follows a centered Gaussian distribution with variance $\frac{p^2}{2}$. Thus, considering the unknown parameter $p$, each component is modeled as multiplicative noise following a centered Gaussian distribution $\Nc\left(0,\frac{1}2\right)$.}
\JI{les 2 phrases disent la même chose?}

\CH{Based on \eqref{Equ:jointgaussian}, we propose the following observation model of a complex image $\sv$ of $N$ voxels :}
\begin{equation}
    \sv=\Hv(\mv\odot\pv)+\nv
    \label{Equ:IPB}
\end{equation}
\CH{where $\sv\in\Cbb^{N\times 1}$ is an observation in the image-domain, after any specific backprojection (in SAR) or beamforming (in US) from measured time-domain signals to image-domain,
$\Hv\in\R^{N\times N}$ is a blurring %circulant degradation
matrix whose structure will be described in Subsect.~\ref{sec:ExperimentalSetup}, and $\nv$ is an i.i.d. noise following a complex circular Gaussian distribution, with zero mean and variance $\gamma^2$.
$\mv$ is also an i.i.d. noise following a complex circular Gaussian distribution with zero mean, but with variance $\frac12$, independent of $\nv$.
$\odot$ represents element-wise multiplication (i.e., the Hadamard product).
Finally, $\pv\in\R^{N\times 1}$ is the positive unkown echogenecity in image-domain.}
It is important to clarify that, in the SAR community, the term ``reflectivity map" typically refers to the clean image $\pv$, free from multiplicative noise\suppCH{, while ``echogenicity map" often denotes an image corrupted by such noise}\remCH{"echogenicity map" in SAR ? (R2)}.
However, to align with the terminology used in the US community and \JI{in conformity with} our previous work \cite{Diff_US_eusipco}, this paper defines the reflectivity map as $\ov = \mv \odot \pv$, and the echogenicity map as $\pv$.

Directly solving the inverse problem from $\sv$ to $\pv$ is challenging, so most despeckling approaches operate on transformed measurements~\cite{NLM_SAR2014, NLM_SAR2019_code, NLM_US2009_OBNLM_code, NLM_US2016, AD_both2002_SRAD_code, AD_SAR2015, AD_US2007_OSRAD, AD_US2014_ADMSS_code, BF_natural1998_code, BF_SAR2011, BF_US2010, wavelet_SAR2001, wavelet_SAR2002, wavelet_US2006, wavelet_US2010, CNN_SAR2020_1, CNN_SAR2020_2, CNN_SAR2020_3,  CNN_SAR2021_1_code_semi, CNN_SAR2021_2_code_self, CNN_SAR2020_4_code_self, CNN_US2018, CNNGAN_US2022_code, CNN_US2023, CNN_US2022_code_self, CNN_US2024_self, GAN_SAR2024, GAN_US2023, Diff_both_sddpm, Diff_SAR_ddpm, Diff_SAR_swin}.
These methods often ignore the additive noise $\nv$, which can be significant, especially in ultrafast imaging scenarios like scanSAR or plane-wave US.
To adapt natural image filtering techniques to SAR and US, signed beamformed images are typically converted via magnitude calculation and envelope detection, with some methods applying logarithmic transformations to compress the dynamic range and linearize the multiplicative noise.
While these steps simplify the problem, they may discard valuable information. 

\begin{figure}[pos=hbt]
    \centering
    \figc[width=0.8\linewidth]{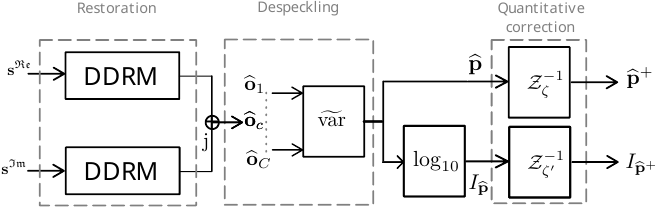}
    \caption{
    \label{fig:flow_inverse}
    Flowchart of the proposed method. \JI{The inputs $\mathbf s^\mathfrak{Re}$, $\mathbf s^\mathfrak{Im}$ are images} normalized in $[-1,1]$, either raw or beamformed in case of SAR and US. The output is either a natural image $\widehat {\mathbf p}^+$, or a log-scale image $I_{\widehat{\mathbf p}^+}$. \CH{Modified to include the real and imaginary parts}}
\end{figure}

By contrast, our approach operates directly on untransformed images, preserving the full statistical characteristics of both signal and noise.
Specifically, the first step of our method estimates the reflectivity map $\ov=\mv \odot \pv$ using a diffusion-based linear inverse problem solver.
The second step removes the multiplicative noise $\mv$ to recover the underlying $\pv$.
We graphically present the overall method in a flowchart in Fig.~\ref{fig:flow_inverse} and in Algorithm~\ref{alg:variance_diffusion}.
The technical details of these two stages are provided in Sections \ref{sec:Method_2} and \ref{sec:Method_3}, respectively.

%\YZ{Algorithm~\ref{alg:variance_diffusion} provides a synthetic view of the method, for the sake of clarity.}

\begin{algorithm}[t]
\caption{Diffusion Variance-based despeckling}
\label{alg:variance_diffusion}
\begin{algorithmic}[1]
\REQUIRE Observation $\sv$; forward operator $\Hv$; additive-noise level
$\gamma$; pretrained diffusion denoiser $\boldsymbol{\epsilon_{\theta}}$; number of samples
$C$; calibrated inverse mapping $\mathcal{Z}_{\zeta}$ or $\mathcal{Z}_{\zeta'}$.
\FOR{$c=1,\ldots,C$}
    \STATE Generate an independent conditional restoration
    $\widehat \ov_c \leftarrow \operatorname{DDRM}[\mathfrak{Re}(\sv),\Hv,\gamma;\epsilon_{\theta}] + \text j \operatorname{DDRM}[\mathfrak{Im}(\sv),\Hv,\gamma;\epsilon_{\theta}]$
    
    % $\widehat\ov_{c}\leftarrow
    % \operatorname{DDRM}(\sv,\Hv,\gamma;\epsilon_{\theta})$.
\ENDFOR
\STATE $\mathrm{var}[\widehat\ov_c]\leftarrow(C-1)^{-1}\sum_{c=1}^{C}|\widehat\ov_{c}-C^{-1}\sum_{c=1}^{C}\widehat\ov_{c}|^2$.
\STATE $\widehat\pv \leftarrow \mathrm{var}[\widehat\ov_c]$.
\IF{Natural images}
\STATE $\widehat\pv^{+} \leftarrow \mathcal{Z}_{\zeta}^{-1}(\widehat\pv)$
\ELSIF{High-dynamic-range images}
\STATE $\widehat\pv^{+} \leftarrow \mathcal{Z}_{\zeta'}^{-1}(\log_{10}(\widehat\pv))$\remCH{we should obtain a $I_p$ here ? or I am wrong ?}
\ENDIF
\RETURN $\widehat\pv^{+}$.
\end{algorithmic}
\end{algorithm}

\subsection{Diffusion-based Linear Inverse Problem Solving}
\label{sec:Method_2}

To restore high-quality images from degraded observations (such as recovering the desired ground truth from system measurements), an inverse problem can be formulated and then solved using Bayes' rule. In this framework, diffusion-based inverse problem solvers leverage the physical degradation model to define the likelihood (posterior) term and incorporate prior knowledge through a pretrained diffusion model.

Denoising Diffusion Restoration Models (DDRMs)~\cite{diffIPS_ddrm} are a prominent example under this paradigm, specifically designed for solving linear inverse problems. They have been successfully applied across various domains—including computer vision, audio, and astronomy—due to their speed, effectiveness, and robustness. The core idea of DDRMs is to reformulate linear inverse problems as denoising tasks by leveraging singular value decomposition (SVD) and to synthesize the missing components of the observed data through a diffusion-based sampling process.

In this paper, DDRM is employed \CH{separately on real and imaginary parts of the observation $\sv$} to estimate \CH{real and imaginary parts of the }reflectivity map $\ov$\suppCH{ from the observation $\sv$}. Specifically, the linear inverse problem model formulated as: 
\begin{equation}
    \sv = \Hv\ov + \nv = \Uv\Lambdab\Vv\T \ov + \nv
    \label{Equ:inverseProblem},
\end{equation}
with $\mathrm{svd}(\Hv) = \Uv\Lambdab\Vv\T$, is transformed to $\overline{\sv} = \overline{\ov} + \overline{\nv}$ with $\overline{\sv}=\Lambdab^{\dagger} \Uv^{\top} \sv$, $\overline{\ov}=\Vv^{\top} \ov$, and $\overline{\nv}=\Lambdab^{\dagger} \Uv^{\top} \nv$. Here, $\Lambdab^{\dagger}$ denotes the generalized (Moore–Penrose) inverse of the diagonal matrix $\Lambdab = \operatorname{Diag}(\lambda_1, \ldots, \lambda_N)$, where the eigenvalues $\lambda_i$ are ordered such that $\lambda_1 > \cdots > \lambda_N$.

The transformed additive noise $\overline{\nv} \sim \mathcal{N}(\mathbf{0}, (\gamma \Lambdab^{\dagger})^2)$ exhibits varying noise levels across elements, with the standard deviation of the $i$-th element given by $\gamma / \lambda_i$. During the diffusion sampling process, if $\overline{\nv}^{(i)}$ is infinite (i.e., $\lambda_i = 0$), the update at index $i$ relies solely on the diffusion prior, as the corresponding observation $\overline{\sv}^{(i)}$ is too noisy to be informative. Conversely, if $\overline{\nv}^{(i)}$ is finite, the observation contributes to the update, with its influence determined by the relative magnitude of $\gamma / \lambda_i$ and the diffusion model noise level, defined as $\sqrt{(1 - \overline{\alpha}_t)/\overline{\alpha}_t}$~\cite{diffIPS_ddrm}.

\subsection{Diffusion-based Multiplicative Noise Reduction}
\label{sec:Method_3}
The target of this paper is to quantitativly estimate the echogenicity $\pv$ from the observation $\sv$ by removing all three \CH{perturbations}\suppCH{components}: the additive noise $\nv$, the system degradation $\Hv$, and the multiplicative noise $\mv$.
The removal of additive noise and system degradation effects can be accomplished by directly applying DDRM to solve a linear inverse problem $\sv  = \Hv \ov + \nv$.
\JI{More precisely, the real and imaginary parts are estimated separately and combined in a speckled complex image:
\begin{equation}
    \widehat \ov_c = \operatorname{DDRM}\left[\sv^{\mathfrak{Re}}\right] + \text j \operatorname{DDRM}\left[\sv^{\mathfrak{Im}}\right].
\end{equation}
}
%...to produce an estimate of the reflectivity map \cite{DRUS}
%
%\CH{The removal of additive noise and system degradation effects is accomplished by applying DDRM separately to both real and imaginary components. For the real component, it consists to solve the linear inverse problem $\sv^\mathfrak{Re}  = \Hv \ov^\mathfrak{Re} + \nv$ to produce an estimate of the reflectivity map \cite{DRUS}:
%\begin{equation}
%    \widehat{\ov}^\mathfrak{Re}
    %=\widehat{\mv \odot \pv}
%    =\operatorname{DDRM}\left[\sv^\mathfrak{Re}\right].
%\end{equation}
%The same process is independently applied to the imaginary component.}

Because of the stochastic character of the diffusion sampling process, the mean or the median of a set of samples is often computed to improve the reliability of the estimation results, while the empirical variance provides an uncertainty map.

Interestingly, the uncertainty map is expected to be non-uniform, highlighting object boundaries. This is because the accurate restoration of sharp regions presents greater difficulty than that of smooth regions, leading to increased uncertainty at the boundaries. Due to the inherent characteristics of $\ov$, which is zero-mean and signed, each element within $\ov$ can be viewed as residing on a boundary. As a result, it is expected that the variance map of $\widehat{\ov}$ will emphasize not only the boundaries in the clean image $\pv$ but the regions where the amplitude of $\pv$ is high. The extent to which each region is highlighted will depend on the values of $\pv$. 
This property was empirically characterized in \cite{Diff_US_eusipco} by the following model: 
\begin{equation}
    \widehat{\ov}_c = \mv\odot\pv + \sqrt{\pv} \odot\gv_c,
    \label{Equ:modelBeforeCorrection}
\end{equation}
where $\widehat\ov_c$ represents the $c$-th sample, and $\gv_c$ follows a zero mean complex circular Gaussian distribution~\cite{Diff_US_meius}, with variance $\frac12$, to account for generative stochasticity.
%and $\beta$ is a parameter empirically set as 0.5 to yield a favorable result.
It can be easily checked that $\Ebb_c \left[\widehat\ov_c\right] = \mv\odot\pv$ and $\mathrm{var}_c\left[\widehat\ov_c\right] = \pv$.
\suppCH{Consequently,} \cite{Diff_US_eusipco} \suppCH{defines the echogenicity map estimator as an empirical variance:
$%\begin{equation}
    \widehat\pv =  \widetilde{\mathrm{var}}[\widehat\ov_c^\mathfrak{Re}]
    = \frac1{C-1}\sum_{c=1}^{C}
    \left| \widehat\ov_c^\mathfrak{Re} - \overline{\widehat\ov_c^\mathfrak{Re}} %\frac1{C}\sum_{c=1}^{C}\widehat\ov_c
    \right|^2,
$%\end{equation}
where $\overline{\widehat \ov^{\mathfrak{Re}}}=\frac1C\sum_{c=1}^C \widehat\ov_c^{\mathfrak{Re}}$
denotes the empirical mean.}

\CH{To finally estimate $\pv$, we propose to calculate the empirical variance from the reconstructed complex image:
\begin{equation}
    \widehat \pv = \varemp[\widehat \ov_c] = \frac12 \frac1{C-1} \sum\limits_{c=1}^C \left |\widehat \ov_c - \overline{\widehat \ov} \right|^2
    \label{Equ:p_BeforeCorrection}
\end{equation}
where $\overline{\widehat \ov}=\frac1C\sum_{c=1}^C \widehat\ov_c$ denotes the empirical mean.}

\CH{SAR and US images of echogenicity map $\widehat \pv$ are usually displayed after a normalized log-compression step
\begin{equation}
    I_{\hat \pv} = 10\log_{10}\left(\frac{\varemp(\widehat \ov_c)}{\max[\varemp(\widehat \ov_c)]}\right).
    \label{Equ:bmode}
\end{equation}
This image is also known as B-mode in the medical US community.
}

\subsubsection{Quantitative Correction for Natural Images}
By extending the range of experiments, we observed that the relationship between $\mathrm{var}[\hat{\ov}_c]$ and $\pv$ exhibits a logistic rather than a linear trend. This phenomenon arises from boundary effects. First, in regions where the values of the underlying $\mv \odot \pv$ approach the limits of the training dataset (bounded by $-1$ and $1$ in this work), the variability of the restoration diminishes due to the lack of training data beyond these bounds. Second, in regions where $\mv \odot \pv$ is close to zero, the signal component in the observation becomes comparable or even weaker than the noise component, resulting in nearly complete noise contamination. In this case, the restoration process cannot effectively separate signal from noise, causing portions of the signal to be removed along with the noise. As a result, the stochasticity in these regions does not follow a linear relationship with $\pv$. Based on these findings, we propose a corrected model to better characterize the stochastic behaviour of diffusion sampling:
\begin{equation}
    \widehat\ov_c = \mv\odot\pv + \sqrt{\mathcal{Z}_{\zeta}(\pv)}\odot\gv_c,
\label{Equ:modelAfterCorrection1}
\end{equation}
where 
\begin{equation}
    \mathcal{Z}_{\zeta}(\pv) = \underbrace{\zeta_a + \frac{\zeta_d - \zeta_a}{1+\zeta_b^{(\pv - \zeta_c)}}}_{\text{logistic}} + \underbrace{\zeta_f\pv}_{\text{linear}}.
\label{Equ:modelAfterCorrection2}
\end{equation}
Here, $\zeta_a$ and $\zeta_d$ represent the asymptotic maximum and minimum values of the logistic function, $\zeta_b$ controls the logistic growth rate, and $\zeta_c$ is the midpoint. A linear component with coefficient $\zeta_f$ is included to prevent infinities during inversion. Therefore, $\Ebb[\widehat\ov_c] = \mv\odot\pv$ and $\mathrm{var}[\widehat\ov_c] = \mathcal{Z}_{\zeta}(\pv)$. The mean of multiple diffusion samples still predicts the values of $\ov$ while the values of $\pv$ are estimated by:
\begin{equation}
\widehat\pv^{+} = \mathcal{Z}_{\zeta}^{-1} \left(\widetilde{\mathrm{var}}[\widehat\ov_c]\right),
\label{Equ:modelAfterCorrection3}
\end{equation}
where the superscript $(\cdot)^+$ is used to differentiate from the estimator in \eqref{Equ:p_BeforeCorrection}. To implement this method, we first determine model parameters ($\zeta_a$, $\zeta_b$, $\zeta_c$, $\zeta_d$, $\zeta_f$), and then compute $\widehat\pv^{+}$ %using \eqref{Equ:modelAfterCorrection3}
via grid interpolation, as $\mathcal{Z}_\zeta^{-1}$ has no closed-form expression. 

For parameter estimation, we leverage a synthetic observation dataset created based on \eqref{Equ:IPB} from clean natural images picked from the ImageNet dataset \cite{ImageNet}. Using this synthetic dataset, the empirical variance of $\widehat\ov_c$ is calculated from $C$ diffusion samples per observation. The model parameters are then approximated by fitting the relationship between $\widetilde{\mathrm{var}}[\widehat\ov_c]$ and $\pv$ with $\mathcal{Z}_\zeta$. The details about parameter estimation are in Sect.~\ref{sec:NumericalExpe}.

%Once the model function $\mathcal{Z}_\zeta(\pv)$ is fully defined, the next step is to calculate its inverse as in \eqref{Equ:modelAfterCorrection3}. Since there is no closed-form solution for this inversion, we utilize grid interpolation. 
%To create an appropriate grid, the upper ($\phi_{r}$) and the lower ($\phi_{l}$) bounds of the potential value range of $p$ are calculated as
% \begin{equation}
%     \phi_{r} = \zeta_c + \frac{\max(\widetilde{\mathrm{var}}[\widehat\ov_c]) - \mathcal{Z}_{\zeta}(\zeta_c)}{\zeta_f}
% \end{equation}
% \begin{equation}
%     \phi_{l} = \zeta_c - \frac{\mathcal{Z}_{\zeta}(\zeta_c) - \min(\widetilde{\mathrm{var}}[\widehat\ov_c])}{\zeta_f},
% \end{equation}
% where $\max(\cdot)$ and $\min(\cdot)$ return the maximum and minimum values across all elements of the input, respectively. These bounds ensure that the grid domain covers the range required for accurate computation of \eqref{Equ:modelAfterCorrection3}. Next, we define the grid coordinates $[\Dv_x, \Dv_y]$, where $\Dv_x$ is a linearly spaced vector between $\phi_l$ and $\phi_r$ with $nx$ points, and $\Dv_y$ represents the corresponding values of $\mathcal{Z}_{\zeta}(\Dv_x)$. Finally, $\widehat\pv^{+}$ is then calculated by employing one-dimensional interpolation.

\subsubsection{Quantitative Estimation for High-Dynamic-Range Images}

Due to the high dynamic range in echogenicity maps for SAR and US, model parameter estimation requires synthetic echogenicity maps that better represent this variability. In this study, in addition to using natural images directly as ground truth ($\pv = \pv_{na}$), we also consider the case where $\pv = e^{4\pv_{na}}$, with $\pv_{na}$ representing the natural image, to simulate realistic echogenicity distributions. In the second scenario, directly fitting the empirical variance $\widetilde{\mathrm{var}}[\widehat\ov_c]$ to $\pv$ presents a challenge, as the exponential scaling redistributes the data unevenly, resulting in dense clustering of smaller values and sparse dispersion of larger values. This uneven data distribution limits the reliability of parameter estimation by biasing the fit towards a narrow range.

To address this issue, we apply log compression to both the empirical variance and $\pv$ before fitting, ensuring a more balanced and representative data distribution. The logarithmic base is set to 10 to align with the decibel (dB) scale commonly used in SAR and US. After log-compression, we model the relationship between $\log_{10}(\mathrm{var}[\widehat\ov_c])$ and $\log_{10}(\pv)$ using a ``logistic plus linear" model $\mathcal{Z}_\zeta'$:
\begin{equation}
    \begin{aligned}
        & I_{\widehat\pv^+}
        %\log_{10}(\mathrm{var}[\widehat\ov_c])
        \approx \mathcal{Z}_{\zeta'}(\log_{10}(\pv))
        = & \underbrace{\zeta_a' + \frac{\zeta_d' - \zeta_a'}{1 + \zeta_b'^{(\log_{10}(\pv) - \zeta_c')}}}_{\text{logistic}} + \underbrace{\zeta_f' \log_{10}(\pv)}_{\text{linear}}.
    \end{aligned}
    \label{Equ:modelAfterCorrection2log}
\end{equation}
Theoretically, this ``logistic plus linear" model remains effective as the boundary effects persist post-compression, and the linear component prevents infinite values upon inversion. The values of ${\log_{10}(\pv)}$ can then be estimated by inversion through grid interpolation.

To avoid scale-related biases and ensure stable regression, both $\mathrm{var}[\widehat\ov_c]$ and $\pv$ are normalized to the range $[0, 1]$ before fitting the model in either \eqref{Equ:modelAfterCorrection2} or \eqref{Equ:modelAfterCorrection2log}.

\section{Image Quality Metrics}
\label{sec:Metrics}
To objectively evaluate image quality and ensure fair comparisons across approaches, this section defines the metrics used in the experimental analysis. Both full-reference metrics and non-reference metrics are considered. The following notation is adopted: $\Iv_r$ represents the restored image, $\Iv_n$ the observed noisy image, and $\Iv_g$ the ground truth image, %all of size $M \times N$, 
with $(i, j)$ indexing pixel coordinates.

\subsection{Full-Reference Metrics}
Mean Absolute Error (MAE) and Mean Squared Error (MSE) evaluate pixel-wise errors between $\Iv_r$ and $\Iv_g$, where MAE represents average error magnitude, and MSE emphasizes larger deviations. Lower values for both metrics indicate better quality.

%\begin{equation}
% \mathrm{MAE} = \frac{1}{M N} \sum_{i,j} \left| \Iv_g(i, j) - \Iv_r(i, j) \right|,
% \end{equation}
% \begin{equation}
% \mathrm{MSE} = \frac{1}{M N} \sum_{i,j} \left( \Iv_g(i, j) - \Iv_r(i, j) \right)^2.
% \end{equation}

Structural Similarity Index (SSIM)~\cite{SSIM} evaluates perceptual similarity by comparing luminance, contrast, and structure. It is defined as:
\begin{equation}
\mathrm{SSIM}(\Iv_g, \Iv_r) = \frac{(2\mu_g\mu_r + C_1)(2\sigma_{gr} + C_2)}{(\mu_g^2 + \mu_r^2 + C_1)(\sigma_g^2 + \sigma_r^2 + C_2)},
\end{equation}
where $\mu_g$, $\mu_r$, $\sigma_g$, $\sigma_r$, and $\sigma_{gr}$ are the local means, standard deviations, and cross-covariance for images $\Iv_g$ and $\Iv_r$.  $C_1=0.01^2, C_2=0.03^2$ are constants to stabilize the calculation. The standard deviation of the isotropic Gaussian function used to avoid blocking artefacts in estimating local statistics is 1.5. SSIM ranges from -1 to 1, with 1 indicating perfect similarity. 

Peak Signal-to-Noise Ratio (PSNR)~\cite{PSNR} expresses the ratio between the maximum possible signal power and the disturbing noise power, calculated as:
\begin{equation}
\mathrm{PSNR} = 10\log_{10}\left(\frac{\mathrm{MAX}^2}{\mathrm{MSE}}\right),
\end{equation}
where $\mathrm{MAX}=1$ is the maximum possible pixel intensity. Higher PSNR values indicate better quality.

\subsection{Non-Reference Metrics}
To evaluate the effectiveness of speckle smoothing, the Speckle Suppression and Mean Preservation Index (SMPI)~\cite{SMPI1,SMPI3} is utilized. The local SMPI is defined as:
\begin{equation}
\mathrm{SMPI}_{(i,j)} = \left( R + \left| \mathrm{E}[\Iv_n^p] - \mathrm{E}[\Iv_r^p] \right| \right)\left(\frac{\mathrm{var}[\Iv_r^p]}{\mathrm{var}[\Iv_n^p]}\right),
\end{equation}
where
\begin{equation}
R = \frac{\max(\mathrm{E}[\Iv_r^p]) - \min(\mathrm{E}[\Iv_r^p])}{\mathrm{E}[\Iv_n^p]},
\end{equation}
and the superscript $(\cdot)^p$ denote a $7 \times 7$ patch centered on pixel $(i,j)$. The final SMPI value is calculated as the average of local SMPI values across all homogeneous regions of the image. Homogeneous regions are determined using the Speckle Index (SI):
\begin{equation}
    \mathrm{SI}_{(i,j)} = \frac{\mathrm{var}[\Iv_n^p]}{\mathrm{E}[\Iv_n^p]}, \quad \mathrm{SI}_{global} = \frac{\mathrm{var}[\Iv_n]}{\mathrm{E}[\Iv_n]}.
\end{equation}
Pixels are determined to belong to homogeneous areas if $\mathrm{SI}_{(i,j)} \leq 0.9 * \mathrm{SI_{global}}$, focusing SMPI evaluation on areas with uniform intensity and ensuring a reliable assessment of smoothing performance. A lower SMPI indicates stronger speckle smoothing.

Resolution~\cite{resolution1, resolution2, resolution3} $\xi$ quantifies spatial detail retention, calculated as the percentage of pixels in the auto-correlation function exceeding 75\% of its maximum value, with lower values indicating better resolution.

Generalized Contrast-to-Noise Ratio (gCNR)~\cite{gCNR} assesses contrast within predefined regions of interest (ROIs), formulated as:
\begin{equation}
\mathrm{gCNR} = 1 - \int_{-\infty}^\infty \min \left\{f_{\text{in}}(v), f_{\text{out}}(v)\right\} dv,
\end{equation}
where $f_{\text{in}}(v)$ and $f_{\text{out}}(v)$ are histograms of pixel intensities inside and outside the target region. The metric varies from 0 to 1, where values closer to 1 indicate better contrast.

\section{Numerical experiment}
\label{sec:NumericalExpe}
A numerical experiment was conducted to estimate model parameters across different scenarios and to compare the proposed method with other state-of-the-art despeckling techniques. 

\subsection{Experimental Setup}
\label{sec:ExperimentalSetup}
The dataset for this experiment is based on 96 natural images selected from the ImageNet~\cite{ImageNet} test set, avoiding feature homogeneity and ensuring a broad even distribution of the ground-truth values. Each image was converted to grayscale, cropped to a size of $256 \times 256$ pixels, normalized to the range [0,1], and denoted as $\pv_{na}$. Observations ($\sv$) were then generated according to \eqref{Equ:IPB} for four distinct cases.

\textbf{Case 1:} The simplest scenario, where $\pv = \pv_{na}$ and the degradation matrix $\Hv$ is an identity matrix.
  
\textbf{Case 2:} A setup tailored for ideal SAR and US, where $\pv = e^{4\pv_{na}}$ to capture the high dynamic range, and $\Hv$ is the identity matrix indicating an assumption that the blurring effect in the imaging system is negligible.

\textbf{Case 3:} A configuration intended for real high-resolution SAR such as spotlight SAR, where $\pv = e^{4\pv_{na}}$ and $\Hv$ is an anisotropic blurring operator constructed from spatially invariant 2D blurring kernels. The 2D kernel is composed of two 1D components: a Gaussian lateral kernel with a standard deviation ($\sigma_{\text{lat}}$) of 0.8 pixels, and a cosine-modulated Gaussian axial kernel with a standard deviation ($\sigma_{\text{axi}}$) of 0.8 pixels, mimicking the impulse response.
%each element of the discretized lateral kernel is calculated as $\exp(-0.5 (x / \sigma_{\text{lat}})^2)$, with $x$ over the range from $- \lceil 2\sigma_{\text{lat}} \rceil$ to $\lceil 2\sigma_{\text{lat}} \rceil$ where $\lceil \cdot \rceil$ round a number up to the nearest integer. The axial kernel, mimicking the impulse response, is a cosine-modulated Gaussian with a standard deviation $\sigma_{\text{axi}}$ of 0.8. Each axial kernel element is computed as $\cos(\pi x) \exp(-0.5 (x / \sigma_{\text{axi}})^2)$, for values of $x$ over the same range.

\textbf{Case 4:} Another scenario, with the same anisotropic blurring structure as Case 3 but with increased kernel widths, setting $\sigma_{\text{lat}}$ and $\sigma_{\text{axi}}$ to 1.2 pixels, corresponding to imaging modalities with a low resolution such as unfocused US.

The diffusion model used in this experiment is adapted from a pre-trained model\footnote{Downloaded from \href{https://openaipublic.blob.core.windows.net/diffusion/jul-2021/256x256_diffusion_uncond.pt}{https://openaipublic.blob.core.windows.net/ diffusion/jul-2021/256x256\_diffusion\_uncond.pt}} introduced in \cite{guidedDiffusion}. This base model has a U-Net backbone with approximately 554 million parameters and was trained on the ImageNet~\cite{ImageNet} dataset, which consists of 1,281,167 color natural images. Each training image was cropped to $256 \times 256 \times 3$ and normalized to the range [-1, 1]. Training was conducted over 1.98 million iterations with a batch size of 256. The diffusion process employed a linear noise schedule spanning 1000 timesteps. The Adam optimizer was used for training, configured with $\beta_1 = 0.9$, $\beta_2 = 0.999$, and a learning rate of 0.0001.%\remCH{is this clear enough that the training was not done by us ?}

Since this study focuses on grayscale rather than color images, we modified the base model by changing the input channels from three to one and adding a $1\times1$ zero-initialized convolution layer at the output to produce grayscale images.%\remCH{I don't understand the role of a 1x1 convolution layer to produce grayscale. Is it obvious ?}
Prior to loading, the weights of the base model input layer were summed along the RGB channel dimension to accommodate the single grayscale input. The modified model was then fine-tuned on grayscale-converted ImageNet images with the same hyperparameters, except for 5000 iterations. Although the model was trained on clean images rather than the multiplicative noise-corrupted images ($\mv\odot\pv$) it is ultimately tested on, our experimental results show that this difference does not significantly compromise the performance, as reported in \cite{DRUS}, demonstrating the robustness of the model.

Observations were synthesized by first generating multiplicative noise $\mv \sim \mathcal{N}(\mathbf{0}, \Iv)$ and applying it to the clean image $\pv$ via element-wise multiplication, resulting in $\mv \odot \pv$. This product was normalized to the range $[-0.9, 0.9]$, slightly narrower than the training image range $[-1, 1]$ to prevent zero variance at peak values. The normalized signal was then degraded by $\Hv$, yielding $\Hv(\mv \odot \pv)$. Finally, independent additive noise $\nv \sim \mathcal{N}(\mathbf{0}, \gamma^2 \Iv)$, with $\gamma$ set to 0.01, 0.03, or 0.06, was added. This setup models a wide range of imaging scenarios, from ideal to realistic, and from slight to severe degradation, allowing us to comprehensively evaluate the performance of the proposed method.

\subsection{Sensitivity to Number of Samples}

\begin{figure}[pos=hbt]
    \centering
    \figc[width=.8\linewidth]{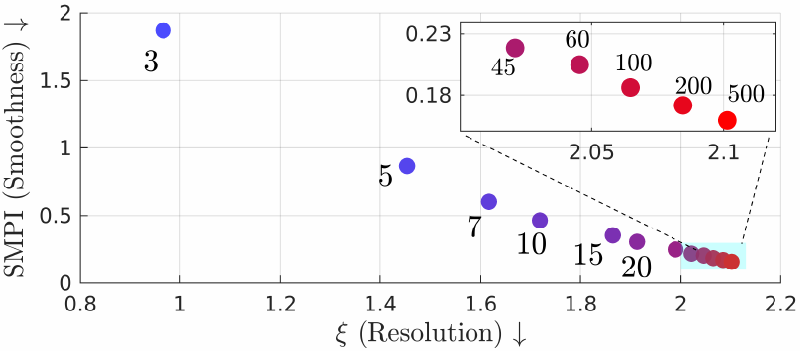}
    \figc[width=\linewidth]{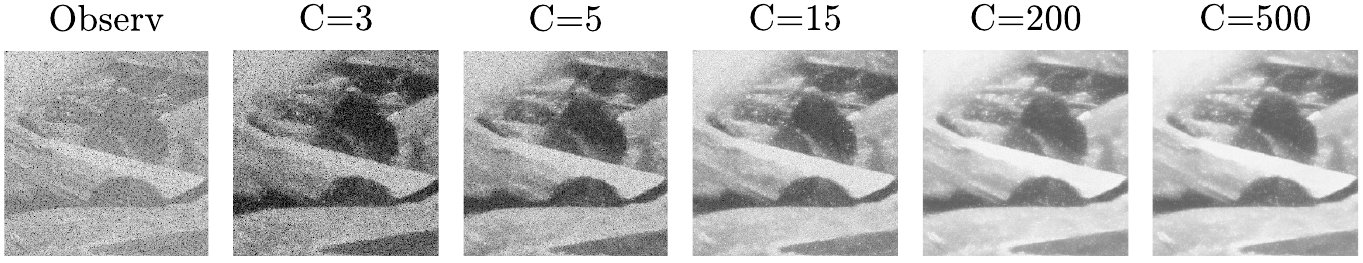}
    \caption{
        \label{fig:SensitivityNumSamples}
Sensitivity of empirical variance to the number of diffusion samples: SMPI-$\xi$ trend (top) and qualitative examples in dB with a dynamic range of $[-90, 0]$ (bottom). The color gradient (blue to red) represents the number of diffusion samples (3-500) used for variance calculation.}
\end{figure}

As the proposed approach is based on the empirical variance of diffusion samples, it is essential to determine the appropriate number $C$ of samples. Therefore, we evaluate the sensitivity of $\widetilde{\mathrm{var}}[\widehat\ov_c]$ to $C$, using a single observation from the dataset prepared for Case 2, with additive noise of standard deviation of 0.01. Each diffusion sampling process was performed with 50 iteration steps. The effect of varying $C$ from 3 to 500 is demonstrated quantitatively and qualitatively in Fig.~\ref{fig:SensitivityNumSamples}.
A total of 1,623 samples were used to ensure the independence between the points with different values of $C$. The convergence rate diminishes as $C$ grows, with $C \approx 20$ marking a turning point where further increases yield diminishing returns. For subsequent numerical experiments, $C$ is set to $200$ to balance computational efficiency and estimation accuracy.
\newpage

\begin{figure*}[pos=ht]
\centering
\input{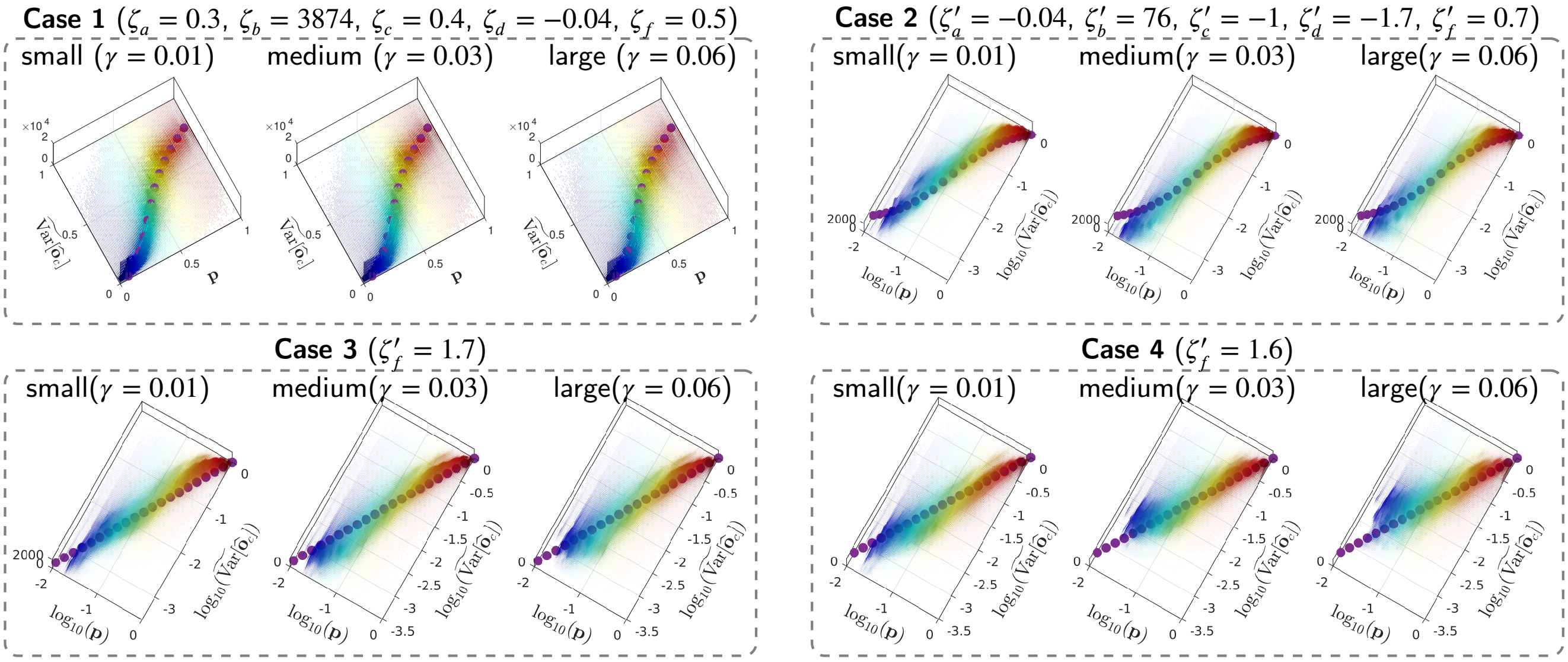}
\caption{
\label{fig:NumericalExpe_models}
3D histograms of the relationship between empirical variance and ground truth across cases and noise levels. The third dimension is the number of points. Color represents the value of the ground truth.}
\end{figure*}

\begin{table*}
\caption{
\label{Tab: numericalOne}
Quantitative comparison of methods across cases and additive noise levels on the numerical dataset. Best values bolded.
}
\centering
\setlength{\tabcolsep}{2.5pt} 
\renewcommand{\arraystretch}{1.1}
\scalebox{0.77}{
\begin{tabular}{@{}cc|cccc|cccc|cccc@{}}
\hline
                                            &                             & \multicolumn{4}{c|}{small ($\gamma = 0.01$)}                                                                                                                             & \multicolumn{4}{c|}{medium ($\gamma = 0.03$)}                                                                                                                             & \multicolumn{4}{c}{large ($\gamma = 0.06$)}                                                                                                                             \\ \cline{3-14} 
                                            &                             & \multicolumn{1}{c|}{MAE}                & \multicolumn{1}{c|}{MSE}                & \multicolumn{1}{c|}{SSIM}               & PSNR [dB]                            & \multicolumn{1}{c|}{MAE}                & \multicolumn{1}{c|}{MSE}                & \multicolumn{1}{c|}{SSIM}               & PSNR [dB]                            & \multicolumn{1}{c|}{MAE}                & \multicolumn{1}{c|}{MSE}                & \multicolumn{1}{c|}{SSIM}               & PSNR [dB]                           \\ \hline
\multicolumn{1}{c|}{\multirow{6}{*}{\rotatebox[origin=c]{90}{\textbf{Case 1}}~}} & NLM                         & \multicolumn{1}{c|}{0.12±0.05}          & \multicolumn{1}{c|}{0.03±0.02}          & \multicolumn{1}{c|}{0.31±0.07}          & 16.50±2.27                      & \multicolumn{1}{c|}{0.14±0.05}          & \multicolumn{1}{c|}{0.03±0.02}          & \multicolumn{1}{c|}{0.26±0.05}          & 15.89±2.37                      & \multicolumn{1}{c|}{0.17±0.06}          & \multicolumn{1}{c|}{0.04±0.03}          & \multicolumn{1}{c|}{0.19±0.03}          & 14.50±2.51                     \\
\multicolumn{1}{c|}{}                       & BLF                         & \multicolumn{1}{c|}{0.12±0.05}          & \multicolumn{1}{c|}{0.02±0.02}          & \multicolumn{1}{c|}{0.34±0.09}          & 16.85±2.34                      & \multicolumn{1}{c|}{0.14±0.05}          & \multicolumn{1}{c|}{0.03±0.02}          & \multicolumn{1}{c|}{0.28±0.06}          & 15.92±2.33                      & \multicolumn{1}{c|}{0.17±0.06}          & \multicolumn{1}{c|}{0.04±0.03}          & \multicolumn{1}{c|}{0.20±0.04}          & 14.38±2.38                     \\
\multicolumn{1}{c|}{}                       & SRAD                        & \multicolumn{1}{c|}{0.12±0.05}          & \multicolumn{1}{c|}{0.02±0.02}          & \multicolumn{1}{c|}{0.39±0.07}          & 17.17±2.48                      & \multicolumn{1}{c|}{0.14±0.06}          & \multicolumn{1}{c|}{0.03±0.02}          & \multicolumn{1}{c|}{0.33±0.06}          & 16.09±2.46                      & \multicolumn{1}{c|}{0.17±0.06}          & \multicolumn{1}{c|}{0.04±0.03}          & \multicolumn{1}{c|}{0.27±0.05}          & 14.42±2.50                     \\
\multicolumn{1}{c|}{}                       & \multicolumn{1}{l|}{SCUNet} & \multicolumn{1}{l|}{0.15±0.05}          & \multicolumn{1}{l|}{0.04±0.02}          & \multicolumn{1}{l|}{0.25±0.11}          & \multicolumn{1}{l|}{14.60±2.12} & \multicolumn{1}{l|}{0.15±0.05}          & \multicolumn{1}{l|}{0.04±0.02}          & \multicolumn{1}{l|}{0.25±0.10}          & \multicolumn{1}{l|}{14.79±2.22} & \multicolumn{1}{l|}{0.16±0.05}          & \multicolumn{1}{l|}{0.04±0.03}          & \multicolumn{1}{l|}{0.20±0.08}          & \multicolumn{1}{l}{14.25±2.25} \\
\multicolumn{1}{c|}{}                       & $\widehat\pv$                         & \multicolumn{1}{c|}{0.15±0.06}          & \multicolumn{1}{c|}{0.03±0.03}          & \multicolumn{1}{c|}{0.32±0.07}          & 15.51±2.81                      & \multicolumn{1}{c|}{0.17±0.06}          & \multicolumn{1}{c|}{0.04±0.03}          & \multicolumn{1}{c|}{0.29±0.06}          & 14.62±2.81                      & \multicolumn{1}{c|}{0.20±0.07}          & \multicolumn{1}{c|}{0.06±0.04}          & \multicolumn{1}{c|}{0.26±0.06}          & 13.21±3.04                     \\
\multicolumn{1}{c|}{}                       & $\widehat\pv^{+}$                        & \multicolumn{1}{c|}{\textbf{0.09±0.03}} & \multicolumn{1}{c|}{\textbf{0.01±0.01}} & \multicolumn{1}{c|}{\textbf{0.40±0.13}} & \textbf{19.12±2.17}             & \multicolumn{1}{c|}{\textbf{0.09±0.03}} & \multicolumn{1}{c|}{\textbf{0.01±0.01}} & \multicolumn{1}{c|}{\textbf{0.38±0.11}} & \textbf{18.74±1.97}             & \multicolumn{1}{c|}{\textbf{0.10±0.03}} & \multicolumn{1}{c|}{\textbf{0.02±0.01}} & \multicolumn{1}{c|}{\textbf{0.33±0.10}} & \textbf{18.20±2.12}            \\ \hline
\multicolumn{1}{c|}{\multirow{6}{*}{\rotatebox[origin=c]{90}{\textbf{Case 2}}~}} & NLM                         & \multicolumn{1}{c|}{0.28±0.06}          & \multicolumn{1}{c|}{0.09±0.03}          & \multicolumn{1}{c|}{0.32±0.04}          & 10.82±1.74                      & \multicolumn{1}{c|}{0.23±0.07}          & \multicolumn{1}{c|}{0.07±0.03}          & \multicolumn{1}{c|}{0.33±0.05}          & 12.03±2.27                      & \multicolumn{1}{c|}{0.20±0.06}          & \multicolumn{1}{c|}{0.05±0.03}          & \multicolumn{1}{c|}{0.28±0.04}          & 13.19±2.32                     \\
\multicolumn{1}{c|}{}                       & BLF                         & \multicolumn{1}{c|}{0.27±0.06}          & \multicolumn{1}{c|}{0.09±0.03}          & \multicolumn{1}{c|}{0.41±0.07}          & 10.99±1.79                      & \multicolumn{1}{c|}{0.23±0.07}          & \multicolumn{1}{c|}{0.07±0.03}          & \multicolumn{1}{c|}{0.44±0.08}          & 12.15±2.33                      & \multicolumn{1}{c|}{0.20±0.06}          & \multicolumn{1}{c|}{0.05±0.03}          & \multicolumn{1}{c|}{0.39±0.07}          & 13.30±2.41                     \\
\multicolumn{1}{c|}{}                       & SRAD                        & \multicolumn{1}{c|}{0.27±0.06}          & \multicolumn{1}{c|}{0.09±0.03}          & \multicolumn{1}{c|}{0.37±0.06}          & 10.92±1.78                      & \multicolumn{1}{c|}{0.23±0.07}          & \multicolumn{1}{c|}{0.07±0.03}          & \multicolumn{1}{c|}{0.35±0.05}          & 12.00±2.28                      & \multicolumn{1}{c|}{0.20±0.06}          & \multicolumn{1}{c|}{0.06±0.03}          & \multicolumn{1}{c|}{0.28±0.04}          & 12.97±2.28                     \\
\multicolumn{1}{c|}{}                       & \multicolumn{1}{l|}{SCUNet} & \multicolumn{1}{l|}{0.20±0.06}          & \multicolumn{1}{l|}{0.05±0.02}          & \multicolumn{1}{l|}{0.48±0.13}          & \multicolumn{1}{l|}{13.76±2.59} & \multicolumn{1}{l|}{0.21±0.06}          & \multicolumn{1}{l|}{0.06±0.03}          & \multicolumn{1}{l|}{\textbf{0.46±0.14}} & \multicolumn{1}{l|}{12.83±2.24} & \multicolumn{1}{l|}{0.22±0.08}          & \multicolumn{1}{l|}{0.07±0.03}          & \multicolumn{1}{l|}{\textbf{0.43±0.15}} & \multicolumn{1}{l}{12.42±2.75} \\
\multicolumn{1}{c|}{}                       & $\widehat\pv$                         & \multicolumn{1}{c|}{0.21±0.08}          & \multicolumn{1}{c|}{0.06±0.04}          & \multicolumn{1}{c|}{0.33±0.14}          & 13.09±3.00                      & \multicolumn{1}{c|}{0.23±0.08}          & \multicolumn{1}{c|}{0.08±0.04}          & \multicolumn{1}{c|}{0.27±0.14}          & 11.81±2.70                      & \multicolumn{1}{c|}{0.25±0.08}          & \multicolumn{1}{c|}{0.09±0.04}          & \multicolumn{1}{c|}{0.24±0.13}          & 11.27±2.57                     \\
\multicolumn{1}{c|}{}                       & $\widehat\pv^{+}$                        & \multicolumn{1}{c|}{\textbf{0.08±0.04}} & \multicolumn{1}{c|}{\textbf{0.01±0.01}} & \multicolumn{1}{c|}{\textbf{0.54±0.09}} & \textbf{20.52±3.00}             & \multicolumn{1}{c|}{\textbf{0.11±0.04}} & \multicolumn{1}{c|}{\textbf{0.02±0.01}} & \multicolumn{1}{c|}{0.43±0.12}          & \textbf{17.90±2.95}             & \multicolumn{1}{c|}{\textbf{0.10±0.04}} & \multicolumn{1}{c|}{\textbf{0.02±0.01}} & \multicolumn{1}{c|}{0.40±0.12}          & \textbf{18.33±2.96}            \\ \hline
\multicolumn{1}{c|}{\multirow{6}{*}{\rotatebox[origin=c]{90}{\textbf{Case 3}}~}} & NLM                         & \multicolumn{1}{c|}{0.26±0.06}          & \multicolumn{1}{c|}{0.09±0.03}          & \multicolumn{1}{c|}{0.24±0.07}          & 11.00±1.95                      & \multicolumn{1}{c|}{0.22±0.07}          & \multicolumn{1}{c|}{0.07±0.03}          & \multicolumn{1}{c|}{0.27±0.06}          & 12.35±2.44                      & \multicolumn{1}{c|}{0.19±0.06}          & \multicolumn{1}{c|}{0.05±0.03}          & \multicolumn{1}{c|}{0.24±0.04}          & 13.42±2.34                     \\
\multicolumn{1}{c|}{}                       & BLF                         & \multicolumn{1}{c|}{0.26±0.06}          & \multicolumn{1}{c|}{0.08±0.03}          & \multicolumn{1}{c|}{0.38±0.06}          & 11.44±2.07                      & \multicolumn{1}{c|}{0.22±0.07}          & \multicolumn{1}{c|}{0.06±0.03}          & \multicolumn{1}{c|}{0.41±0.08}          & 12.59±2.53                      & \multicolumn{1}{c|}{0.19±0.06}          & \multicolumn{1}{c|}{0.05±0.03}          & \multicolumn{1}{c|}{0.36±0.07}          & 13.59±2.44                     \\
\multicolumn{1}{c|}{}                       & SRAD                        & \multicolumn{1}{c|}{0.26±0.06}          & \multicolumn{1}{c|}{0.08±0.03}          & \multicolumn{1}{c|}{0.33±0.05}          & 11.32±2.03                      & \multicolumn{1}{c|}{0.22±0.07}          & \multicolumn{1}{c|}{0.07±0.03}          & \multicolumn{1}{c|}{0.32±0.05}          & 12.37±2.43                      & \multicolumn{1}{c|}{0.19±0.06}          & \multicolumn{1}{c|}{0.05±0.03}          & \multicolumn{1}{c|}{0.26±0.04}          & 13.20±2.28                     \\
\multicolumn{1}{c|}{}                       & \multicolumn{1}{l|}{SCUNet} & \multicolumn{1}{l|}{0.19±0.06}          & \multicolumn{1}{l|}{0.05±0.03}          & \multicolumn{1}{l|}{0.45±0.16}          & \multicolumn{1}{l|}{13.81±2.96} & \multicolumn{1}{l|}{0.25±0.06}          & \multicolumn{1}{l|}{0.08±0.03}          & \multicolumn{1}{l|}{0.34±0.13}          & \multicolumn{1}{l|}{11.34±2.36} & \multicolumn{1}{l|}{0.26±0.07}          & \multicolumn{1}{l|}{0.09±0.04}          & \multicolumn{1}{l|}{0.34±0.13}          & \multicolumn{1}{l}{10.89±2.03} \\
\multicolumn{1}{c|}{}                       & $\widehat\pv$                         & \multicolumn{1}{c|}{0.23±0.07}          & \multicolumn{1}{c|}{0.08±0.04}          & \multicolumn{1}{c|}{0.27±0.13}          & 11.90±2.73                      & \multicolumn{1}{c|}{0.27±0.07}          & \multicolumn{1}{c|}{0.10±0.04}          & \multicolumn{1}{c|}{0.22±0.12}          & 10.64±2.40                      & \multicolumn{1}{c|}{0.29±0.08}          & \multicolumn{1}{c|}{0.10±0.05}          & \multicolumn{1}{c|}{0.19±0.12}          & 10.28±2.24                     \\
\multicolumn{1}{c|}{}                       & $\widehat\pv^{+}$                        & \multicolumn{1}{c|}{\textbf{0.09±0.03}} & \multicolumn{1}{c|}{\textbf{0.01±0.01}} & \multicolumn{1}{c|}{\textbf{0.53±0.11}} & \textbf{19.45±2.53}             & \multicolumn{1}{c|}{\textbf{0.11±0.03}} & \multicolumn{1}{c|}{\textbf{0.02±0.01}} & \multicolumn{1}{c|}{\textbf{0.46±0.11}} & \textbf{17.84±2.23}             & \multicolumn{1}{c|}{\textbf{0.10±0.03}} & \multicolumn{1}{c|}{\textbf{0.02±0.01}} & \multicolumn{1}{c|}{\textbf{0.44±0.12}} & \textbf{18.14±2.13}            \\ \hline
\multicolumn{1}{c|}{\multirow{6}{*}{\rotatebox[origin=c]{90}{\textbf{Case 4}}~}} & NLM                         & \multicolumn{1}{c|}{0.25±0.06}          & \multicolumn{1}{c|}{0.08±0.04}          & \multicolumn{1}{c|}{0.24±0.10}          & 11.22±2.07                      & \multicolumn{1}{c|}{0.21±0.07}          & \multicolumn{1}{c|}{0.06±0.03}          & \multicolumn{1}{c|}{0.34±0.11}          & 12.83±2.64                      & \multicolumn{1}{c|}{0.19±0.06}          & \multicolumn{1}{c|}{0.05±0.03}          & \multicolumn{1}{c|}{0.36±0.10}          & 13.72±2.51                     \\
\multicolumn{1}{c|}{}                       & BLF                         & \multicolumn{1}{c|}{0.24±0.06}          & \multicolumn{1}{c|}{0.07±0.03}          & \multicolumn{1}{c|}{0.35±0.06}          & 11.88±2.15                      & \multicolumn{1}{c|}{0.20±0.07}          & \multicolumn{1}{c|}{0.06±0.03}          & \multicolumn{1}{c|}{0.38±0.08}          & 13.03±2.65                      & \multicolumn{1}{c|}{0.18±0.06}          & \multicolumn{1}{c|}{0.05±0.03}          & \multicolumn{1}{c|}{0.34±0.07}          & 13.82±2.51                     \\
\multicolumn{1}{c|}{}                       & SRAD                        & \multicolumn{1}{c|}{0.24±0.06}          & \multicolumn{1}{c|}{0.07±0.03}          & \multicolumn{1}{c|}{0.29±0.06}          & 11.71±2.11                      & \multicolumn{1}{c|}{0.21±0.07}          & \multicolumn{1}{c|}{0.06±0.03}          & \multicolumn{1}{c|}{0.29±0.06}          & 12.75±2.52                      & \multicolumn{1}{c|}{0.19±0.06}          & \multicolumn{1}{c|}{0.05±0.03}          & \multicolumn{1}{c|}{0.24±0.04}          & 13.38±2.32                     \\
\multicolumn{1}{c|}{}                       & \multicolumn{1}{l|}{SCUNet} & \multicolumn{1}{l|}{0.20±0.06}          & \multicolumn{1}{l|}{0.06±0.03}          & \multicolumn{1}{l|}{0.38±0.15}          & \multicolumn{1}{l|}{13.24±2.69} & \multicolumn{1}{l|}{0.29±0.06}          & \multicolumn{1}{l|}{0.10±0.03}          & \multicolumn{1}{l|}{0.24±0.09}          & \multicolumn{1}{l|}{10.11±1.79} & \multicolumn{1}{l|}{0.31±0.08}          & \multicolumn{1}{l|}{0.12±0.05}          & \multicolumn{1}{l|}{0.26±0.12}          & \multicolumn{1}{l}{9.46±1.89}  \\
\multicolumn{1}{c|}{}                       & $\widehat\pv$                         & \multicolumn{1}{c|}{0.32±0.08}          & \multicolumn{1}{c|}{0.12±0.05}          & \multicolumn{1}{c|}{0.18±0.12}          & 9.52±2.06                       & \multicolumn{1}{c|}{0.29±0.08}          & \multicolumn{1}{c|}{0.10±0.05}          & \multicolumn{1}{c|}{0.19±0.12}          & 10.46±2.61                      & \multicolumn{1}{c|}{0.29±0.08}          & \multicolumn{1}{c|}{0.11±0.05}          & \multicolumn{1}{c|}{0.18±0.11}          & 10.25±2.61                     \\
\multicolumn{1}{c|}{}                       & $\widehat\pv^{+}$                        & \multicolumn{1}{c|}{\textbf{0.10±0.04}} & \multicolumn{1}{c|}{\textbf{0.02±0.01}} & \multicolumn{1}{c|}{\textbf{0.47±0.11}} & \textbf{18.31±2.40}             & \multicolumn{1}{c|}{\textbf{0.10±0.03}} & \multicolumn{1}{c|}{\textbf{0.02±0.01}} & \multicolumn{1}{c|}{\textbf{0.46±0.12}} & \textbf{18.61±2.27}             & \multicolumn{1}{c|}{\textbf{0.11±0.04}} & \multicolumn{1}{c|}{\textbf{0.02±0.01}} & \multicolumn{1}{c|}{\textbf{0.43±0.12}} & \textbf{17.59±2.58}            \\ \hline
\end{tabular}
}

\end{table*}

\subsection{Variance Behavior Quantification}
Each synthesized observation and its corresponding inverse problem model are processed using the fine-tuned diffusion model to generate $\widehat\ov_c$ for \(c = 1, \dots, 200\). The empirical variance $\widetilde{\mathrm{var}}[\widehat\ov_c]$ is computed from these 200 samples for each observation. The relationships between the normalized $\widetilde{\mathrm{var}}[\widehat\ov_c]$ and $\pv$ across all cases and noise levels are visualized as 3D histograms in Fig.~\ref{fig:NumericalExpe_models}. 

These histograms, presented from a top-down angled perspective for clarity, showcase a progressive reduction in the influence of nonlinearity from Case 1 to Case 4. In Case 1, where the ground truth is a natural image and the system correlation matrix $\Hv$ is an identity matrix, the nonlinearity caused by boundary effects is pronounced and cannot be ignored. In Case 2, while the matrix $\Hv$ remains an identity matrix, the ground truth exhibits a high dynamic range, and the nonlinearity is less significant compared to Case 1. Moving to Case 3 and Case 4, where the ground truth maintains a high dynamic range and the matrix $\Hv$ incorporates convolutional kernels to simulate real SAR and US imaging systems, the nonlinear component becomes negligible. Based on this phenomenon, while the general logistic-plus-linear models in \eqref{Equ:modelAfterCorrection2} and \eqref{Equ:modelAfterCorrection2log} are applied to Cases 1 and 2, respectively, to account for nonlinearity, a simplified linear model
\begin{equation}
\log_{10}(\mathrm{var}[\widehat\ov_c]) = \zeta_f' \log_{10}(\pv)
\label{Equ:modelAfterCorrection2log_simpli}
\end{equation}
is employed for Cases 3 and 4. This simplified formulation corresponds to a special case of \eqref{Equ:modelAfterCorrection2log}, where all logistic parameters $\zeta_a$, $\zeta_b$, $\zeta_c$, and $\zeta_d$ are set to zero.

Notably, the shape of the histograms remains largely unaffected by the level of additive noise. This consistency allows the parameters $\zeta$ and $\zeta'$ to be estimated universally for each Case, without differentiation based on noise levels. The fitted values of $\zeta$ and $\zeta'$ for each Case are annotated in Fig.~\ref{fig:NumericalExpe_models}, with the fitted curves shown as purple dotted lines overlaid on the 3D histograms.

\subsection{Comparison with State-of-the-Art}
Using these estimated parameters, $\pv$ in Case 1 and $\log_{10}(\pv)$ in Cases 2 are subsequently inferred through grid interpolation via $\mathcal{Z}_{\zeta}^{-1}(\widetilde{\mathrm{var}}[\widehat\ov_c])$ and $\mathcal{Z}_{\zeta'}^{-1}(\log_{10}(\widetilde{\mathrm{var}}[\widehat\ov_c]))$, respectively. Due to the dominance of linearity in Cases 3 and 4, $\mathcal{Z}_{\zeta'}^{-1}(\log_{10}(\widetilde{\mathrm{var}}[\widehat\ov_c]))$ simplifies to $\log_{10}(\widetilde{\mathrm{var}}[\widehat\ov_c])/\zeta_f'$.  Table~\ref{Tab: numericalOne} presents a quantitative comparison of the proposed method, $\widehat\pv$ and $\widehat\pv^{+}$, against several state-of-the-art approaches, including Non-Local Means (NLM)~\cite{NLM_natural2005_code}, BiLateral Filtering (BLF)~\cite{BF_natural1998_code}, Speckle-Reducing Anisotropic Diffusion (SRAD)~\cite{AD_both2002_SRAD_code}, and Swin-Conv-UNet (SCUNet)~\cite{CNN_SCUNet_natural_code}, across all cases and additive noise levels. The evaluation metrics—MAE, MSE, SSIM~\cite{SSIM}, and PSNR~\cite{PSNR}—are reported as (mean ± standard deviation) calculated over 96 natural images for each scenario.

NLM and BLF are widely used for denoising and despeckling natural images, whereas SRAD is primarily applied to ultrasound and SAR imagery. SCUNet, a learning-based approach, is designed for general-purpose blind denoising. It leverages an advanced transformer-based architecture and a comprehensive synthetic training dataset that accounts for various noise types, including speckle. NLM, BLF, and SRAD were implemented using MATLAB built-in functions: \textit{imnlmfilt}, \textit{imbilatfilt}, and \textit{specklefilt}, respectively. The Python implementation and PyTorch model for SCUNet were sourced from its official GitHub repository\footnote{\href{https://github.com/cszn/SCUNet}{https://github.com/cszn/SCUNet}}. The parameters for each approach were carefully tuned to achieve optimal visual performance, ensuring a fair and consistent comparison. %The final optimal parameters used in the experiments are summarized in Table~\ref{Tab: numericalSTOAparams}.

\begin{figure*}[pos=ht] 
\centering
\begin{tabularx}{\linewidth}{p{2cm}XXXXXXXX}
\small ~ & Observ  &  NLM  &  BLF  &  SRAD  &  SCUNet  &  $\widehat\pv$(\textbf{ours})  &  $\widehat\pv^{+}$(\textbf{ours})  &  GT  \end{tabularx}
\begin{tabular}{@{}cl@{}}
{\renewcommand{\arraystretch}{.8}
\begin{tabular}{@{}l@{}}
\textbf{Case 1}\\$\gamma = 0.01$\end{tabular}}
&\figc[width=0.87\linewidth]{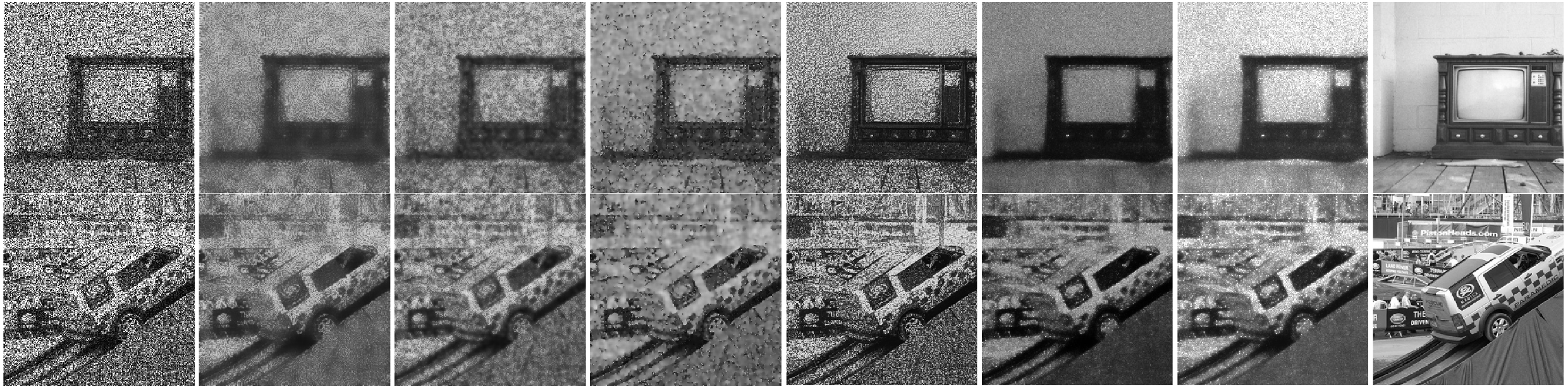}
\\
{\renewcommand{\arraystretch}{.8}
\begin{tabular}{@{}c@{}}
\textbf{Case 2}\\$\gamma = 0.03$\end{tabular}}
&\figc[width=0.87\linewidth]{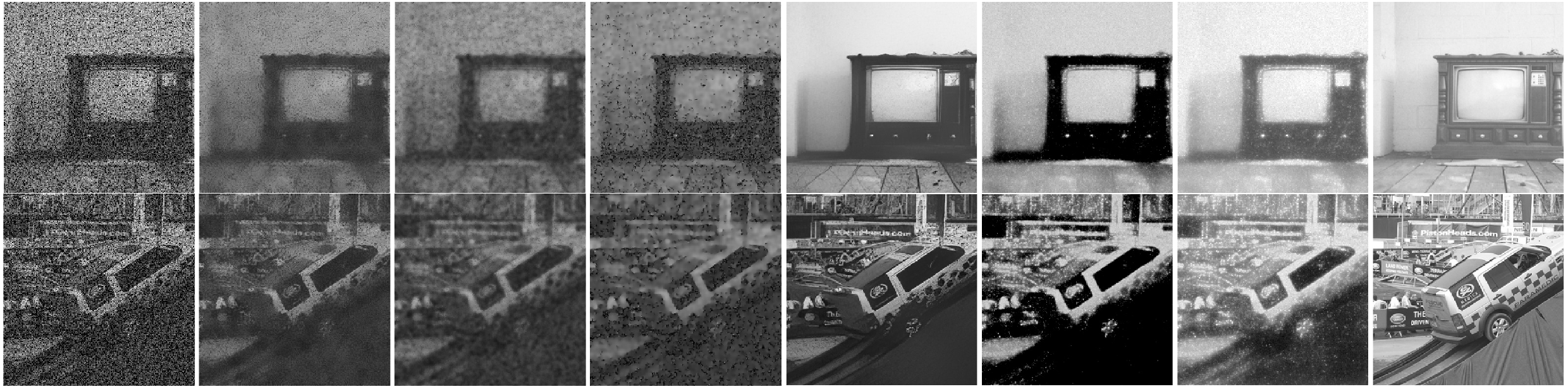}
\\
{\renewcommand{\arraystretch}{.8}
\begin{tabular}{@{}c@{}}
\textbf{Case 4}\\$\gamma = 0.06$\end{tabular}}
&\figc[width=0.87\linewidth]{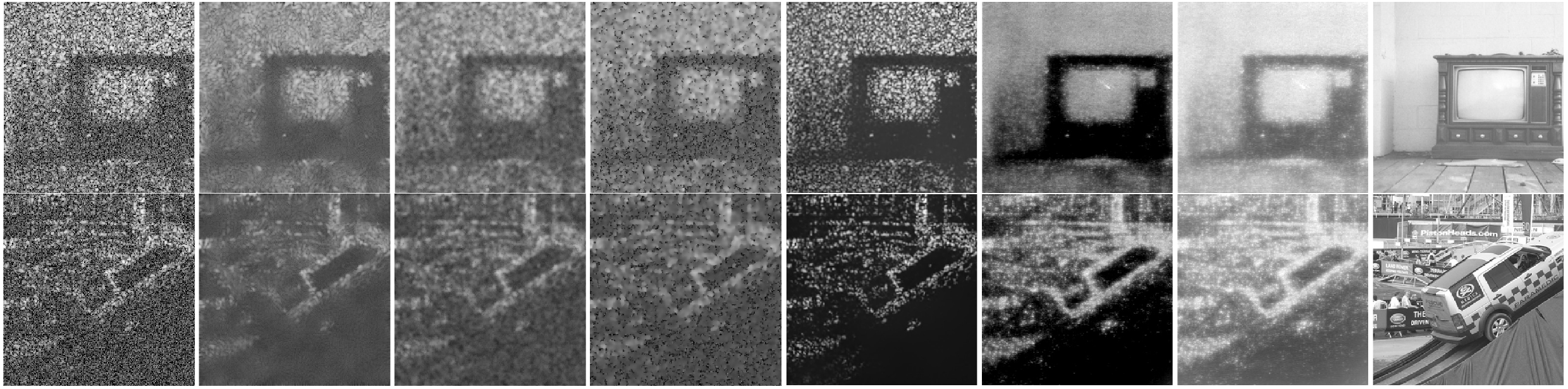}
\end{tabular}

\caption{Qualitative comparison of despeckled images across different cases and noise levels. Case 1 is displayed in linear scale with a value range of $[0, 1]$, while Cases 2 and 4 are shown in dB with a value range of $[-40, 0]$.} 
\label{fig:NumericalExpe_imgs}
\end{figure*}

The quantitative results in Table~\ref{Tab: numericalOne} show that the proposed corrected method ($\widehat\pv^{+}$) consistently achieves top or near-top performance across all cases and metrics, highlighting its robustness and effectiveness. This is further supported by the qualitative comparisons in Fig.~\ref{fig:NumericalExpe_imgs}. Due to space constraints, the qualitative comparison highlights three representative scenarios: Case 1 with $\gamma = 0.01$, Case 2 with $\gamma = 0.03$, and Case 4 with $\gamma = 0.06$. Case 3 exhibits the same noisy aspect as Case 4 for methods that do not consider degradation correction. For each scenario, results from two images are shown. Our method shows a good compromise between denoising and preservation of the dynamic scale of images, either with or without degradation.

\section{Validation on real data}
\label{sec:ValidationRealData}
As discussed in Sect.~\ref{sec:NumericalExpe}, the simplified linear model \eqref{Equ:modelAfterCorrection2log_simpli} is sufficient for real-world SAR and US imaging. Therefore, it is adopted for the experiments in this section.
%
% Diffusion Model
The diffusion model used for both SAR and US is identical to the one employed in Sect.~\ref{sec:NumericalExpe}. It was trained exclusively on the ImageNet dataset~\cite{ImageNet}, without any fine-tuning on SAR or US-specific data. This setting serves two purposes: (1) ensuring a fair comparison with other general-purpose denoising methods, and (2) highlighting the generalizability and robustness of our approach across different imaging modalities.

% H (is assumed to be spatially invariant)
In real-world SAR and US imaging, blurring effects are spatially varying due to wave propagation and diffraction in the medium~\cite{NonStationaryBlur_A.Besson}, requiring $\Hv$ to incorporate nonstationary blur kernels. However, computational complexity poses a significant challenge. Modern SAR systems generate high-resolution images containing hundreds of megapixels, while US systems are required to be real-time for diagnosis and treatment. As a result, implementing a spatially variant $\Hv$, especially with full matrix SVD (required by DDRM), imposes prohibitive computational and memory demands, rendering it impractical for real-world applications. To address this, we assume spatially invariant blurring, significantly reducing complexity. While this may increase model error, it aligns better with practical requirements, especially given the iterative nature of diffusion sampling already challenges inference time.

% Observation (consider both real & imaginary parts)
The observations ($\sv$ in \eqref{Equ:inverseProblem}) in our proposed method are images corrupted by standard Gaussian multiplicative noise, additive noise, and convolutional effects, which closely align with the real and imaginary parts of beamformed SAR and US images. Consequently, for each real-world dataset, the real and imaginary parts are processed separately, and their results are combined to produce the final output. The baseline noisy image and the denoised images before and after correction, are \CH{log-compressed according to \eqref{Equ:bmode}.} \suppCH{ computed as follows:}

\suppCH{
$%\begin{equation}
%    I_{n} = 10\log_{10}\left(\frac{|\sv|^2}{\max(|\sv|^2)}\right)
    I_{n} = 10\log_{10}\left(\frac{(\sv^{\mathfrak{Re}})^2+(\sv^{\mathfrak{Im}})^2}{\max\left[(\sv^{\mathfrak{Re}})^2+(\sv^{\mathfrak{Im}})^2\right]}\right)
$%\end{equation}
}

\suppCH{
$%\begin{equation}
    I_{\hat \pv} = 10\log_{10}\left(\frac{\varemp(\widehat \ov_c)}{\max[\varemp(\widehat \ov_c)]}\right)
$%\end{equation}
}

\remCH{we should use 10 rather than 20 to preserve dimension}

\suppCH{
$%\begin{equation}
    I_{\widehat p^+} = I_{\widehat \pv}/\xi'_f
$%\end{equation}
}

\suppCH{
$%\begin{equation}
%    I_{n} = 10\log_{10}\left(\frac{|\sv|^2}{\max(|\sv|^2)}\right)
    I_{n} = 10\log_{10}\left(\frac{(\sv^{\mathfrak{Re}})^2+(\sv^{\mathfrak{Im}})^2}{\max\left[(\sv^{\mathfrak{Re}})^2+(\sv^{\mathfrak{Im}})^2\right]}\right)
$%\end{equation}
}

\suppCH{
%\begin{align}
$%\begin{equation}
%    \Iv_n &= 20\log_{10}\left(\frac{\sqrt{\sv_\text{real}^2 + \sv_\text{img}^2}}{\max(\sqrt{\sv_\text{real}^2 + \sv_\text{img}^2})}\right),
    \Iv_n = 10\log_{10}\left(\frac{{\sv_\text{real}^2 + \sv_\text{img}^2}}{\max({\sv_\text{real}^2 + \sv_\text{img}^2})}\right),
%\label{Equ:In}
$%\end{equation}
}

\suppCH{
%\\
$%\begin{equation}
    \Iv_{\mathbf{\widehat p}} = 20\log_{10}\left(\frac{\widetilde{\mathrm{var}}_\text{real}[\widehat\ov_c] + \widetilde{\mathrm{var}}_\text{img}[\widehat\ov_c]}{\max(\widetilde{\mathrm{var}}_\text{real}[\widehat\ov_c] + \widetilde{\mathrm{var}}_\text{img}[\widehat\ov_c])}\right),
%\label{Equ:Ivar_beforeCorrection}
$%\end{equation} 
}

\suppCH{
$%\begin{equation}
    \Iv_{\mathbf{\widehat p^+}} =\Iv_{\mathbf{\widehat p}} / \zeta_f',
%\label{Equ:Ivar_afterCorrection}
%\end{align} 
%\end{equation}
$
where $\sv_\text{real}$ and $\sv_\text{img}$ denote the real and imaginary parts of the beamformed noisy image. The terms $\widetilde{\mathrm{var}}_\text{real}[\widehat\ov_c]$ and $\widetilde{\mathrm{var}}_\text{img}[\widehat\ov_c]$ represent the estimated variances of a sequence of $\widehat\ov_c~(c = [1, \dots, C])$ derived from $\sv_\text{real}$ and $\sv_\text{img}$, respectively. The operator $\max(\cdot)$ returns the largest value among all elements.}

\subsection{SAR Despeckling}
\begin{figure*}[pos=ht]
\centering
\includegraphics[width=0.25\textwidth]{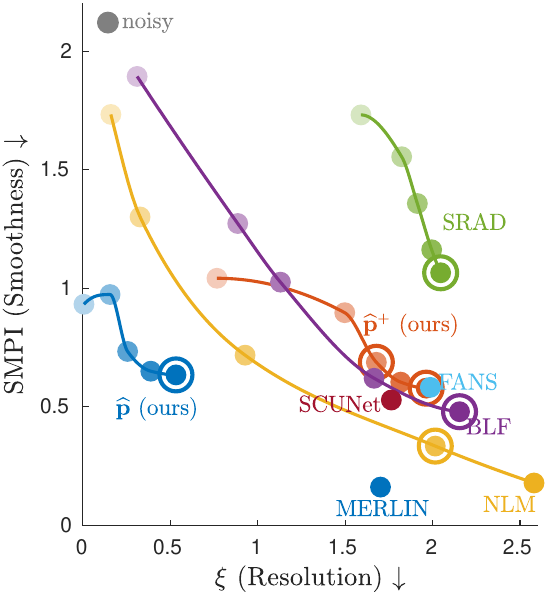}
\includegraphics[width=0.71\textwidth]{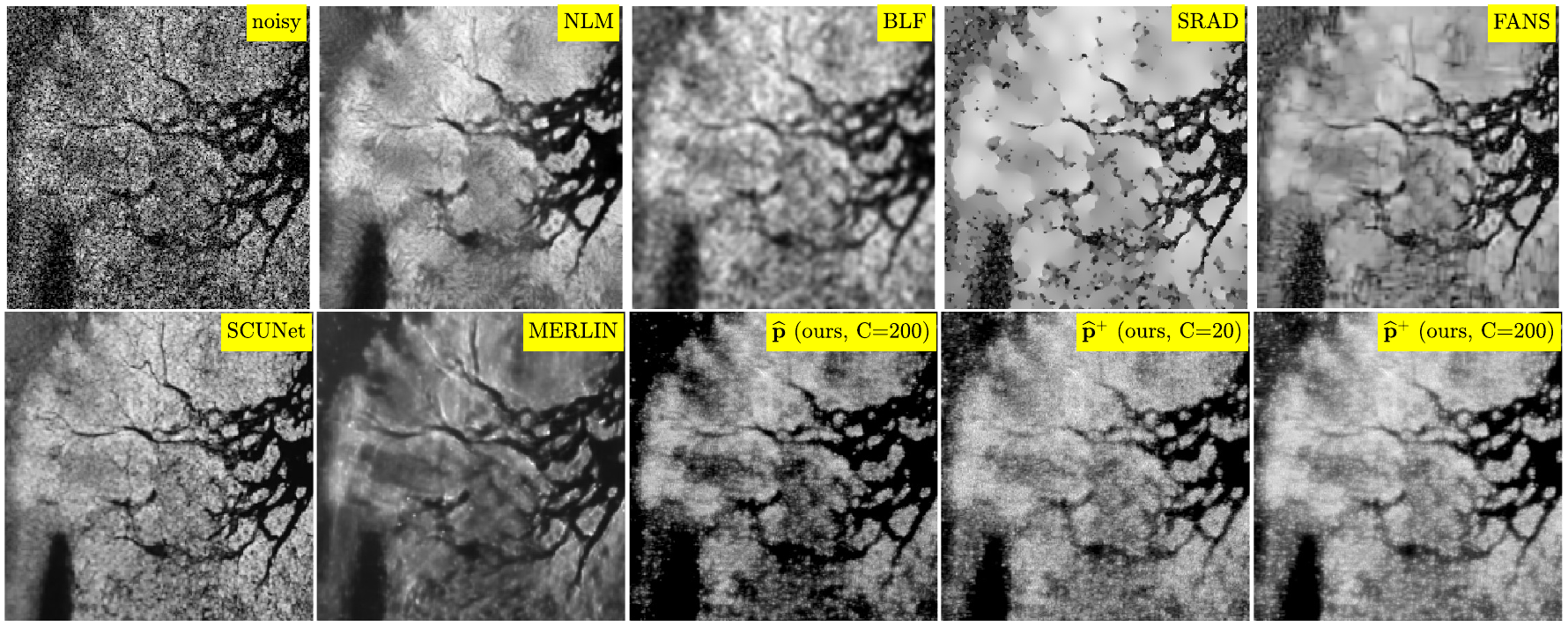} \\
\includegraphics[width=0.25\textwidth]{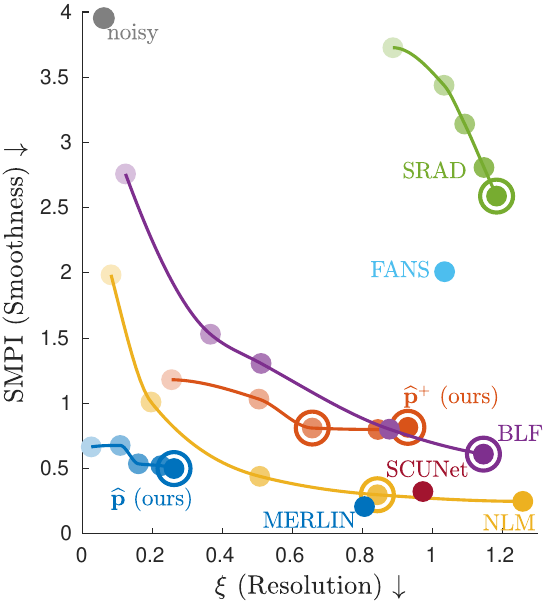}
\includegraphics[width=0.71\textwidth]{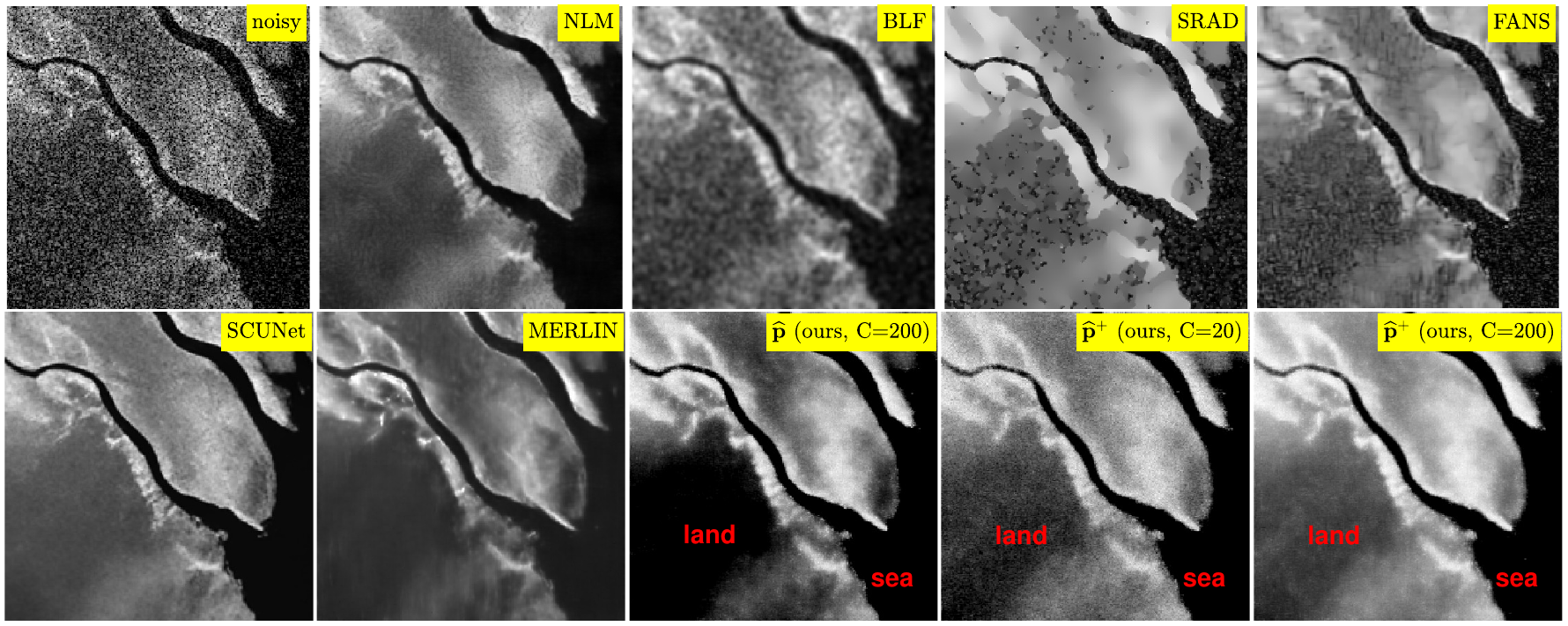} 
\caption{Quantitative and qualitative comparison of despeckled landscape SAR images within a [-30, 0] dB dynamic range.} 
\label{fig:SAR_vali}
\end{figure*}

\begin{figure*}[ht]
\centering
\includegraphics[width=0.25\textwidth]{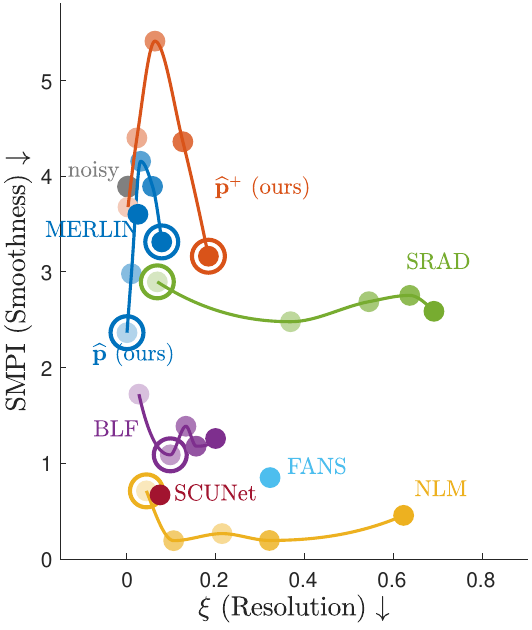}
\includegraphics[width=0.71\textwidth]{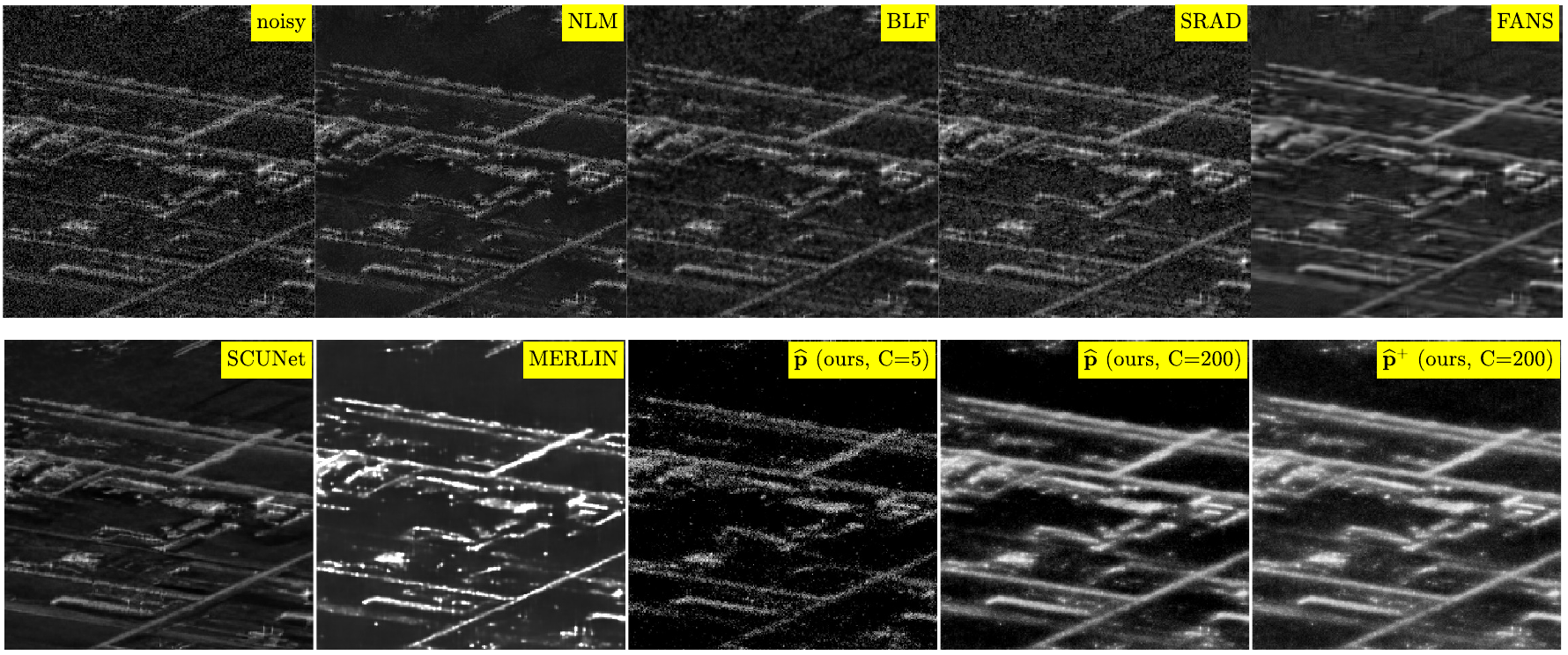} \\
\includegraphics[width=0.25\textwidth]{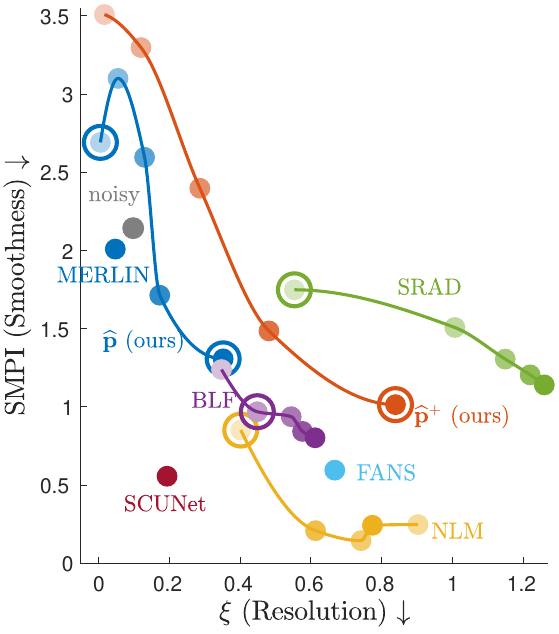}
\includegraphics[width=0.71\textwidth]{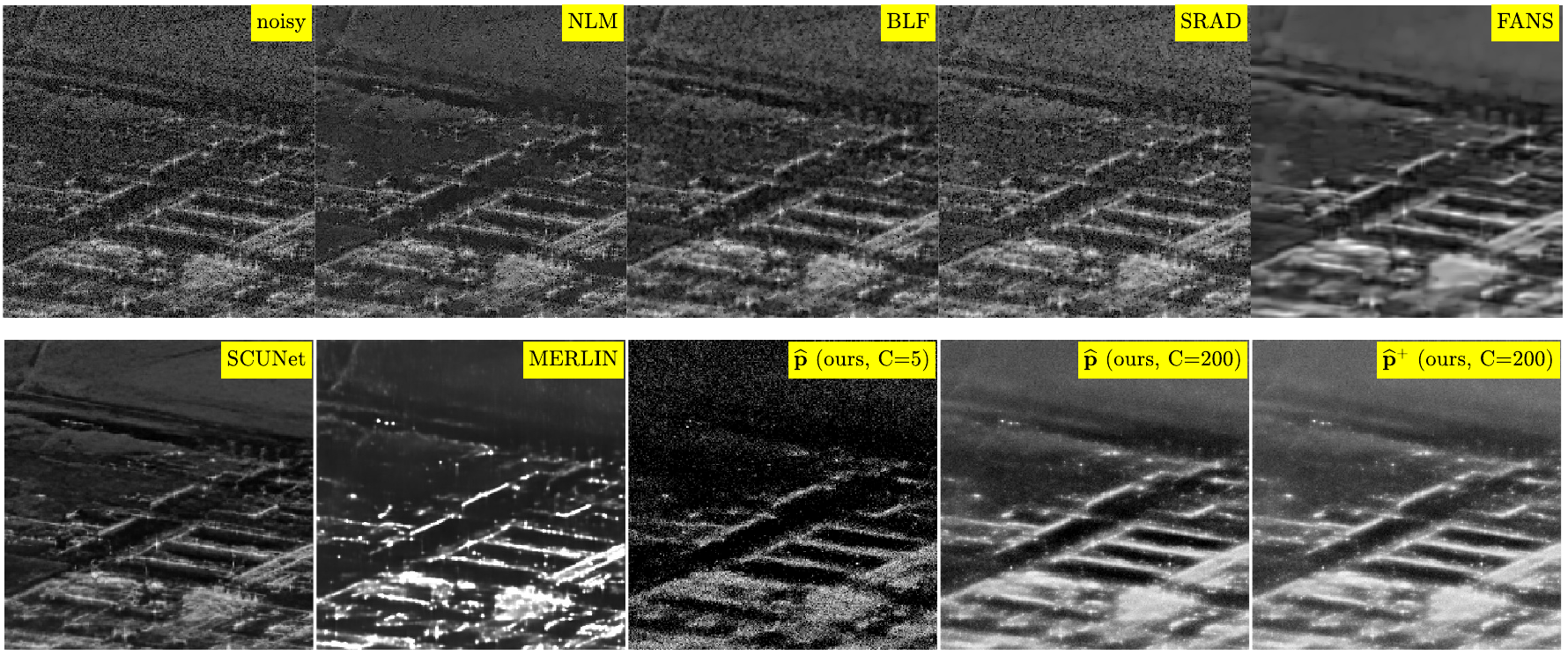} 
\caption{Quantitative and qualitative comparison of despeckled urban SAR images within a [-30, 0] dB dynamic range.
\CH{As in natural SAR, I suggest to keep only two examples : the 1st and 3rd.}
} 
\label{fig:SAR_vali_urban}
\end{figure*}

% Dataset 
%The SAR datasets used for testing consist of two $256 \times 256$ patches extracted from a larger dataset with dimensions of $8291 \times 6374$, acquired from the TerraSAR-X satellite and provided by the European Space Agency (ESA). The scanned region is located at approximately 37° latitude in the Northern Hemisphere and 45° longitude in the Eastern Hemisphere.
%Additional details and access to it are available online\footnote{\href{https://tpm-ds.eo.esa.int/oads/access/collection/TerraSAR-X/productinfo/TSX_OPER_SAR_SL_SSC_20150206T144819_N37-770_E045-342_0000_v0101.SIP.ZIP}{https://tpm-ds.eo.esa.int/oads/access/collection/TerraSAR-X/productinfo/TSX\_OPER\_SAR\_SL\_SSC\_20150206T144819\_N37-770\_E045-342\_0000\_v0101.SIP.ZIP}}.
The SAR dataset used for testing consists of \YZ{five $256 \times 256$ images (two natural and three urban scenes as in Fig.~\ref{fig:SAR_vali} and Fig.~\ref{fig:SAR_vali_urban}), all acquired by the TerraSAR-X satellite. The system operated in single-polarization mode, with the radar signal transmitted and received in the horizontal polarization state (HH). The data were delivered in Single-look Slant-range Complex (SSC) format. The baseline noisy images were log-compressed and their dynamic range was limited to $[-30, 0]$~dB. The two natural images were sourced from the European Space Agency (ESA) and acquired using the Spotlight (SL) imaging mode, whereas the three urban images were sourced from Airbus}\footnote{\href{https://space-solutions.airbus.com/imagery/sample-imagery/radar-constellation-schwedt-germany-staring-spot-light/}{https://space-solutions.airbus.com/imagery/sample-imagery/radar-constellation-schwedt-germany-staring-spot-light/}} \YZ{and acquired using the Staring Spotlight (ST) imaging mode}.

% SOTAs
For comparison, in addition to NLM, BLF, SRAD, and SCUNet (introduced in Sect.~\ref{sec:NumericalExpe}), we use two SAR-specific despeckling methods: Fast Adaptive Nonlocal SAR Despeckling (FANS)~\cite{FANS_SAR_code} and coMplex sElf-supeRvised despeckLINg (MERLIN)~\cite{MERLIN_SAR_code}. FANS is a computationally optimized version of the widely recognized SAR-BM3D~\cite{SAR-BM3D}. SAR-BM3D combines nonlocal methods with advanced tools such as wavelet transforms, transform-domain shrinkage, and Wiener filtering to achieve state-of-the-art denoising performance. However, its high computational cost limits its practical usability. FANS addresses this challenge by reducing computational complexity while retaining the core advantages of SAR-BM3D. MERLIN is a self-supervised despeckling network specifically tailored for SAR imaging. By directly processing the real and imaginary components of single-look complex images, it eliminates the need for training datasets with reference images. This approach leverages SAR-specific data properties, offering robust despeckling performance in practical scenarios. FANS was implemented using the author's open-source MATLAB code\footnote{\href{https://www.grip.unina.it/download/prog/FANS/}{https://www.grip.unina.it/download/prog/FANS/}}, while MERLIN was implemented using the Python package `deepdespeckling'\footnote{\href{https://github.com/hi-paris/deepdespeckling}{https://github.com/hi-paris/deepdespeckling}} which is available on GitHub.

% Quantitative results
%\input{tables_figures/SAR-STOAparams}
To quantitatively evaluate the performance of different methods, two contrasting non-reference metrics are used: SMPI (smoothness) and \(\xi\) (detail preservation). The results are shown on the left-hand side of Fig.~\ref{fig:SAR_vali} \YZ{and Fig.~\ref{fig:SAR_vali_urban}}. Methods without adjustable parameters, such as FANS, SCUNet, MERLIN, and the noisy baseline, are represented by single points. In contrast, trend curves fitted from multiple points are displayed for methods with parameters that control the SMPI-\(\xi\) trade-off. For instance, in NLM, BLF, and SRAD, the degree of smoothing (DOS) was varied, while in our proposed methods, the number of samples (\(C\)) was adjusted. 
%Specific parameter values are detailed in Table \ref{Tab: SAR-STOAparams}. 
%Each trend curve progresses from low \(\xi\) (high resolution) to high \(\xi\) (low resolution), indicated by increasing opacity of the points. 
Quantitatively, the proposed methods, $\widehat{\pv}$ and $\widehat{\pv}^+$, \CH{mostly}\suppCH{significantly} surpass SRAD and compete well with others.
% MERLIN achieves the best smoothness, attributed to its self-supervised training on SAR-specific datasets.

% Qualitative results
For qualitative comparison (right-hand side of Fig.~\ref{fig:SAR_vali} \YZ{and Fig.~\ref{fig:SAR_vali_urban}}), we include results from methods without adjustable parameters alongside representative results from parameterized methods. For parameterized approaches, the displayed images correspond to points highlighted by circles in the trend curves on the left-hand side. While $\widehat{\pv}$ achieves better $\xi$ than $\widehat{\pv}^+$, the grey-level difference between land and sea areas (highlighted in red text in the second patch of Fig.~\ref{fig:SAR_vali}) is preserved in $\widehat{\pv}^+$ but eliminated in $\widehat{\pv}$. This demonstrates the importance of the correction step in preserving critical image features\CH{, especially for landscape images. For urban images, our method show better contrast than most of other methods, except MERLIN. However a smoothing effect degrades the contour of buildings}.

\subsection{Ultrasound Despeckling}
\begin{figure*}[pos=ht]
\centering
    \hspace{-0.3cm}
    \includegraphics[width=0.23\textwidth]{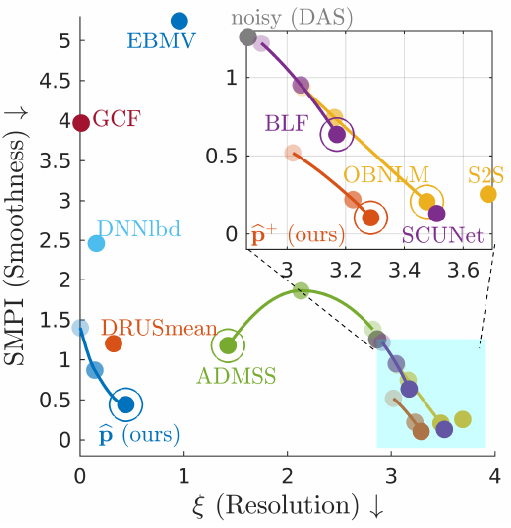}\hspace{-0.1cm}
    \includegraphics[width=0.73\textwidth]{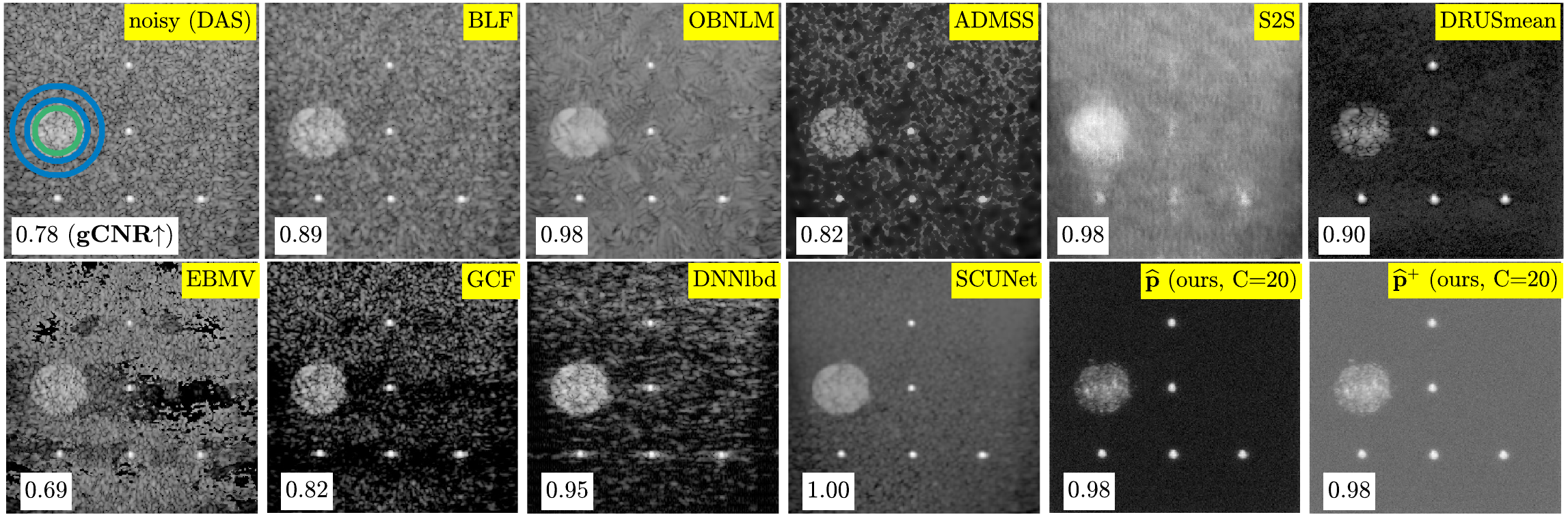} 
\caption{Quantitative and qualitative comparison of ultrasound images on the phantom-based dataset \textit{ER}. Images are in decibels with a dynamic range [-60,0].} 
\label{fig:us_vali}
\end{figure*}

\begin{figure*}[pos=ht]
\centering
    \includegraphics[width=0.97\textwidth]{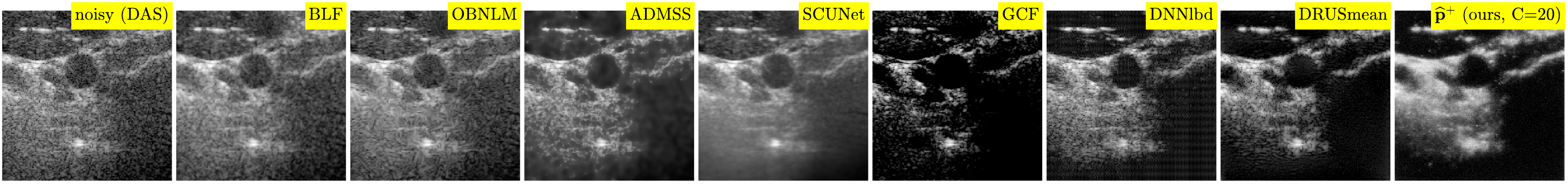} 
    \includegraphics[width=0.97\textwidth]{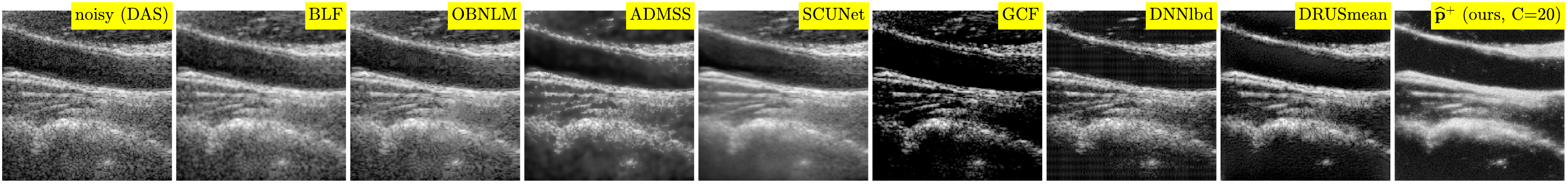} 
\caption{Visual comparison of ultrasound images on the \textit{in-vivo} datasets \textit{CC} (row 1) and \textit{CL} (row 2). All images are in decibels with a dynamic range [-60,0].} 
\label{fig:us_vivoImages}
\end{figure*}

\begin{figure}[pos=ht]
\centering
    \includegraphics[width=0.23\textwidth]{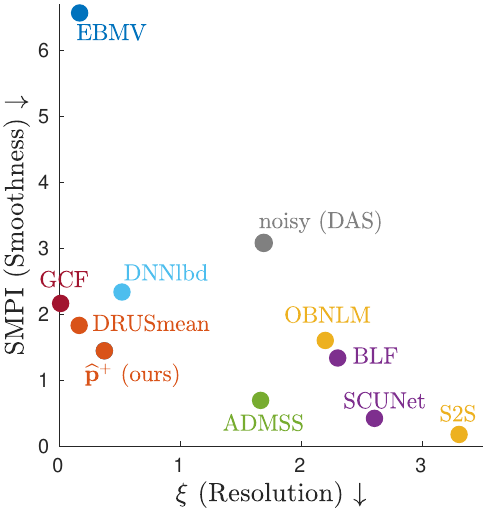}
    \includegraphics[width=0.23\textwidth]{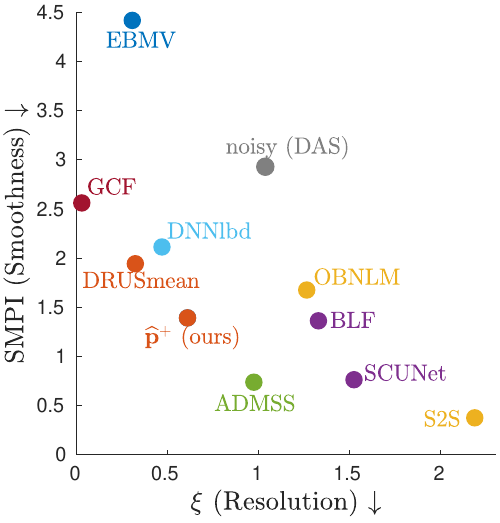}
\caption{Quantitative comparison on \textit{in-vivo} ultrasound datasets: \textit{CC} (left) and \textit{CL} (right)} 
\label{fig:us_vivoScores}
\end{figure}

% Dataset
The evaluation of a proposed approach in the medical US scenario was conducted using one phantom-based dataset (\textit{ER: Experimental Resolution}) and two \textit{in-vivo} datasets (\textit{CC: Carotid Cross-sectional} and \textit{CL: Carotid Longitudinal}), all sourced from the publicly available Plane Wave Imaging Challenge in Medical UltraSound (PICMUS)~\cite{PICMUS}. These datasets were provided in either RF (Radio Frequency) or IQ (In-Phase Quadrature) formats, with our experiments utilizing the IQ format. The data were acquired using a 128-element L11–4v linear-array transducer with a pitch of 0.30 mm, an element width of 0.27 mm, and an element height of 5 mm. The transmit pulse had a central frequency of 5.208 MHz and a bandwidth ratio (BWR) of 67\%.
%, with both the sampling and modulation rates set at 5.208 MHz. 
For each dataset, IQ signals from 11 steered plane waves (angles: $-16\degree$ to $16\degree$) were beamformed using Delay-And-Sum (DAS) with a Tukey window (roll-off factor: 0.25) for receive apodization and an \texttt{f-number} of 1.75. The beamformed data were then coherently compounded to produce the noisy baseline.

% SOTAs
For comparison, BLF and SCUNet (introduced in Sect.~\ref{sec:NumericalExpe}) were retained, while the classical NLM and SRAD were replaced with two more advanced US-specific methods: OBNLM (Optimized Bayesian NLM)~\cite{NLM_US2009_OBNLM_code} and ADMSS (Anisotropic Diffusion filter with Memory based on Speckle Statistics)~\cite{AD_US2014_ADMSS_code}. Additionally, four other US-specific approaches were evaluated: Speckle2Speckle (S2S)~\cite{CNN_US2022_code_self}, Deep Neural Network-based imaging (DNNlbd)~\cite{DNNlbd}, Eigenspace-Based Minimum Variance (EBMV)~\cite{EBMV}, and Generalized Coherence Factor (GCF)~\cite{GCF}.

S2S targets US despeckling, inspired by Noise2Noise~\cite{Noise2Noise}. It trains on simulated paired noisy US images with shared ground truth but different noise patterns. DNNlbd, EBMV, and GCF are US beamforming techniques that reduce sidelobes and noise without despeckling. These non-despeckling methods are included because the medical ultrasound community does not always consider speckle as noise, unlike in SAR imaging where smoothness is prioritized. For instance, US speckle is valuable for motion tracking. In clinical diagnosis, speckle-free and speckle-retained images are often blended to achieve a desired level of ``graininess" based on the clinical task and the physician's preference.

OBNLM\footnote{\href{https://sites.google.com/site/pierrickcoupe/softwares/denoising/speckle-reduction/optimized-bayesian-non-local-means-filter}{https://sites.google.com/site/pierrickcoupe/softwares/denoising/speckle-reduction/optimized-bayesian-non-local-means-filter}} and ADMSS\footnote{\href{https://ww2.mathworks.cn/matlabcentral/fileexchange/52988-anisotropic-diffusion-with-memory-based-on-speckle-statistics-for-ultrasound-images}{https://ww2.mathworks.cn/matlabcentral/fileexchange/52988-anisotropic-diffusion-with-memory-based-on-speckle-statistics-for-ultrasound-images}} were implemented using the open-source MATLAB packages provided by their respective authors. S2S was implemented using the Python code and model from GitHub\footnote{\href{https://github.com/goeblr/Speckle2Speckle}{https://github.com/goeblr/Speckle2Speckle}}. The code and model for DNNlbd, while not publicly available, were kindly provided by the author, for which we express our sincere gratitude. EBMV and GCF were implemented using the USTB toolbox~\cite{USTB}. %Specific parameter values for each approach are detailed in Table \ref{Tab: US-STOAparams}.

%\input{tables_figures/US-STOAparams}

% Results
Fig.~\ref{fig:us_vali} illustrates both quantitative and qualitative results for the \textit{ER} dataset. The quantitative assessment employs SMPI and \(\xi\). For each method, parameters are empirically adjusted to achieve a balance between smoothness and resolution. Additionally, the SMPI-\(\xi\) trade-off curves for BLF, OBNLM, ADMSS, \(\widehat\pv\), and \(\widehat\pv^{+}\) are presented, with grayscale images of these methods linked to the highlighted points on the curves. gCNR measures the contrast between the hyperechoic area and the background (indicated by green-blue circles on the noisy image), with scores noted at the bottom-left corner of the images. 
Quantitatively, \(\widehat\pv\) provides the most favorable SMPI-\(\xi\) balance compared to other approaches. Yet, qualitatively, the background of \(\widehat\pv\) is almost entirely anechoic, which is unrealistic. After correction, \(\widehat\pv^{+}\) displays a background that better reflects reality, highlighting the role of the correction. 

Figs.~\ref{fig:us_vivoImages} and \ref{fig:us_vivoScores} present qualitative and quantitative comparisons on the \textit{in-vivo} datasets, respectively. For these datasets, we found that setting $\zeta_f' = 1$ achieves competitive image quality in terms of smoothness, resolution, and visual contrast compared to other methods, though this configuration is effectively equivalent to estimate echogenicity without quantitative correction and may lead to a loss of quantitative scale conservation. %, and it is justified by the high level of additive noise present in the data. In \textit{in-vivo} imaging, the anatomical complexity of real organs induces more nonlinear scattering during sound propagation compared to \textit{in-vitro} phantoms. This leads to increased modeling error in the system matrix $\Hv$, resulting in a higher additive noise level $\gamma$. As shown in the Case 4 block of Fig.~\ref{fig:NumericalExpe_models}, the fitted slope tends to decrease slightly with increasing $\gamma$. Consequently, using a lower $\zeta_f'$ than the general fitted value ($1.6$) leads to improved performance in this scenario.

\section{Discussion \& Conclusion}
\label{sec:Discussion_Conclusion}
In the context of US imaging, the proposed approach is significantly more computationally efficient than our previous method in \cite{Diff_US_eusipco}. In \cite{Diff_US_eusipco}, the model matrix $\Hv$ was tailored for US, accounting for nonstationary blurring effects. This required a full matrix SVD, leading to high memory and computational costs. For a $256 \times 256$ image, each singular vector matrix occupies approximately $1.5$ GB of memory, and each diffusion sampling step involves two matrix multiplications. On an NVIDIA A100 GPU, one sampling with 50 iterations takes about one minute.
In contrast, this work simplifies $\Hv$ by assuming spatially invariant convolutional kernels, eliminating the need for full SVD. Although this introduces larger model errors and potential quality loss, we compensate by increasing the number of transmissions from 1 to 11 and using a coherently compounded image as the observation. This trade-off between data acquisition and computational speed reduces memory usage and cuts sampling time from one minute to two seconds.

%\subsubsection{Diffusion Model Trained Only on Natural Images}
The diffusion model in \cite{Diff_US_eusipco} was fine-tuned on real US data, while in this work, we use a model trained solely on ImageNet \cite{ImageNet}. This highlights the robustness and generality of our method, as it performs well across both SAR and US without domain-specific fine-tuning. However, this success is partly due to the relatively simple features in the test set. For more complex structures, fine-tuning on SAR or US specific data may still be necessary.

%\subsection{Conclusion}

In this article, we studied the stochasticity of a diffusion model and we showed its potential to address image estimation under multiplicative noise. We improved our previous results on two aspects. On the one hand, we simplify the observation model to avoid any computationaly expensive decomposition of large-size linear operators. On the other hand, we report that the dynamic range is altered in the estimated image, with various degrees of nonlinearity. After conducting extensive numerical experiments, we propose a correction method to improve the dynamic range of the estimated image. Overall, Our approach generically applies to real image deblurring and despeckling without application-specific fine-tuning. Moreover, we show that it can compete with specific methods developed to estimate SAR or US images from degraded observations. Finally, our despeckling method is potentially applicable to other coherent imaging modalities affected by speckle, such as optical coherence tomography (OCT) and synthetic aperture sonar (SAS), up to specific adaptations that are left for future works.
The trained models and source code are available at  \href{https://github.com/Yuxin-Zhang-Jasmine/DiffusionDespeckle_US_SAR}{https://github.com/Yuxin-Zhang-Jasmine/DiffusionDespeckle\_US\_SAR}
%\sout{Further exploration in these domains would help assess the generalizability and adaptability of the approach.}\remCH{to remove}

\bibliographystyle{IEEEtran} 
\bibliography{references}

\end{document}